\documentclass[letterpaper,journal]{IEEEtran}

\usepackage{amsmath}
\usepackage{booktabs}
\usepackage{cite}
\usepackage{graphicx}
\usepackage[caption=false,font=normalsize,labelfont=sf,textfont=sf]{subfig}
\usepackage[hidelinks]{hyperref}

\begin{document}
\AddToHookNext{shipout/foreground}{%
  \put(0,-\dimexpr\paperheight-24pt\relax){\makebox[\paperwidth][c]{\normalfont\fontsize{8}{10}\selectfont This work has been submitted to the IEEE for possible publication. Copyright may be transferred without notice, after which this version may no longer be accessible.}}%
}

\title{Pseudo-Haptics Without Positional Mismatch: Resistance through Four-Stroke Apparent Motion}
\hypersetup{pdftitle={Pseudo-Haptics Without Positional Mismatch: Resistance through Four-Stroke Apparent Motion},
    pdfauthor={Eishin Morishita, Yutaro Hirao, Hiroki Ota, Monica Perusquia-Hernandez, Hideaki Uchiyama, Kiyoshi Kiyokawa}}

\author{Eishin~Morishita\textsuperscript{*}, Yutaro~Hirao\textsuperscript{*}, Hiroki Ota,\\
Monica Perusquia-Hernandez, Hideaki Uchiyama, and Kiyoshi Kiyokawa%
\thanks{\textit{\textsuperscript{*}\,Eishin Morishita and Yutaro Hirao contributed equally to this work and share first authorship.}\protect\\
\textit{(Corresponding authors: Eishin Morishita; Yutaro Hirao.)}}%
\thanks{Yutaro Hirao is with the Faculty of Library, Information and Media Science, University of Tsukuba, Tsukuba, Ibaraki 305-8550, Japan. The other authors are with the Nara Institute of Science and Technology, Ikoma, Nara 630-0192, Japan.\protect\\
E-mail: morishita.eishin.mk7@naist.ac.jp; yutarohirao@gmail.com;\protect\\
tesula22@gmail.com; m.perusquia@is.naist.jp;\protect\\
hideaki.uchiyama@is.naist.jp; kiyo@is.naist.jp.}}

\markboth{Preprint submitted to IEEE Transactions on Visualization and Computer Graphics}%
{Morishita \MakeLowercase{\textit{et al.}}: Pseudo-Haptics Without Positional Mismatch}

\maketitle

\begin{abstract}
Conventional pseudo-haptic techniques often simulate resistance by reducing cursor displacement relative to the user's input, introducing a positional mismatch that can impair interaction. To address this limitation, we propose a method that elicits pseudo-haptic resistance through four-stroke apparent motion (4SAM) within the cursor while preserving the baseline input--position mapping. 4SAM combines forward and reversed phi transitions to produce sustained apparent motion in a single direction. We implement this sequence by modulating the luminance of the cursor's center and edges. In Experiment 1 ($n = 28$), an adaptive staircase estimated the control-to-display gain (C-D gain) that produced perceived resistance equivalent to that induced by the 4SAM stimulus at sequence repetition rates of 1, 2, and 3~Hz. The mean points of subjective equality (0.865, 0.801, and 0.821, respectively) were significantly below a C-D gain of 1.0, although the predicted monotonic frequency effect was not supported. In Experiment 2 ($n = 24$), participants judged whether 2-Hz 4SAM or a Flicker control felt more resistive at six cursor speeds (10--160~mm/s). The mean 4SAM choice rate across speeds was 69.9\% when the intended apparent motion opposed cursor movement, 22.8 percentage points higher than when the directions matched. At every speed, rates were significantly above chance for opposing motion and near chance for matching motion. None reached the 75\% criterion for estimating a speed threshold. Although frequency-based modulation of resistance magnitude remains unestablished, these findings demonstrate the potential of 4SAM as a visual resistance cue during desktop manipulation without altering the baseline input--position mapping.
\end{abstract}


\section{Introduction}
\begin{figure*}[!t]
  \centering
  \includegraphics[width=0.9\linewidth]{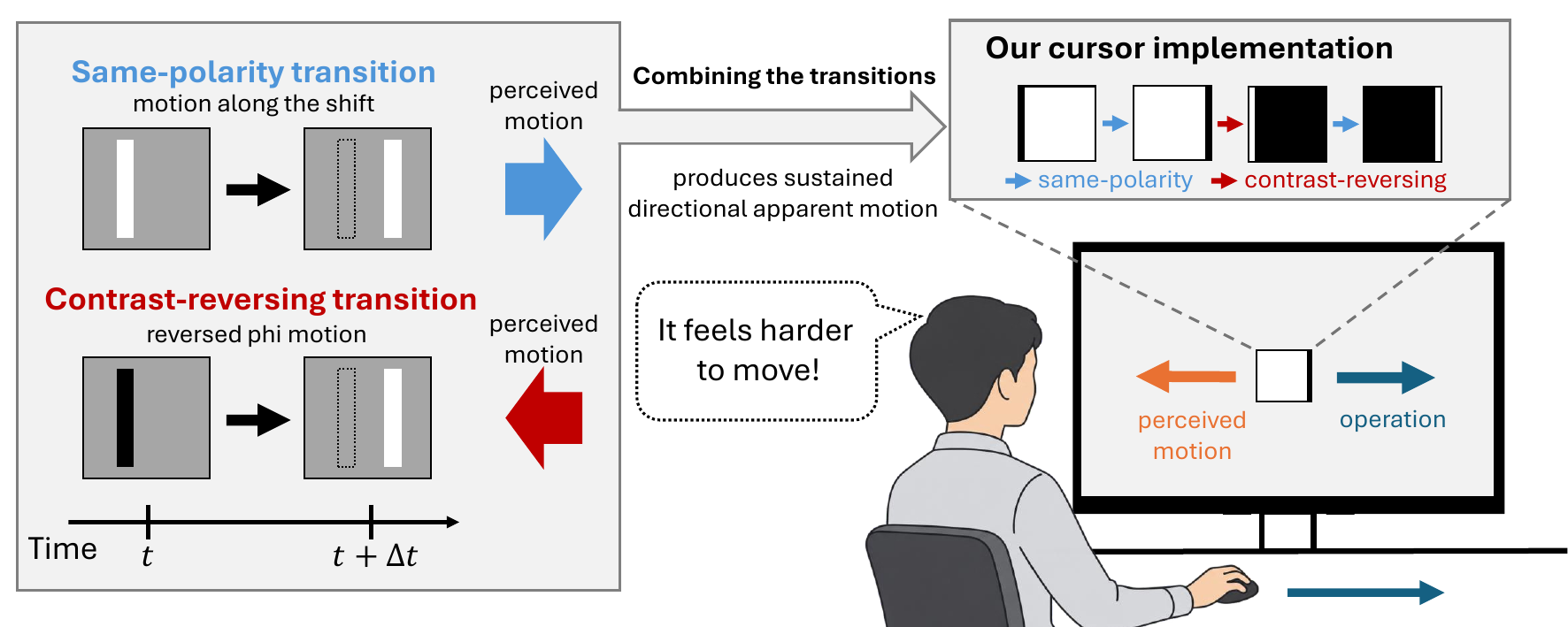}
  \caption{Apparent motion as a cue to resistance. In the left panel, the bar appears at one position and then slightly to its right. Keeping the bar bright favors rightward apparent motion (forward phi). Changing it from dark to bright can instead produce leftward apparent motion (reversed phi). In the right panel, the two types of transition alternate inside the cursor. The example illustrates leftward apparent motion during a rightward drag.}
  \label{fig:teaser}
\end{figure*}

\IEEEPARstart{A}{dding} haptic information to a virtual object manipulation can convey the object states and support an intuitive and efficient interaction across conventional graphical user interfaces, virtual reality, and mixed reality.
Although physical haptic devices can provide such haptic information, constraints on a device's weight, wearability, cost, and workspace limit their applicability~\cite{CulbertsonEtAl2018}.
To address these limitations, pseudo-haptic techniques alter haptic perception through visual feedback and can be implemented without a dedicated force actuator~\cite{LecuyerEtAl2000}.

A conventional pseudo-haptic technique involves manipulating the control-to-display gain (C-D gain), which determines how far an object moves on the screen relative to the user's input.
For example, reducing the C-D gain to 0.8 causes the cursor to travel 80\% of its usual distance for the same input. For a given on-screen distance, a larger reduction in C-D gain from 1.0 requires more input movement and may produce a stronger sense of resistance~\cite{Lecuyer2009,LecuyerEtAl2004}.
However, large visual--motor discrepancies may cause discomfort, impair operability, and weaken the pseudo-haptic effect~\cite{PuschLecuyer2011,UjitokoBan2021,HiraoEtAl2024}.
C-D gain manipulation thus involves a design trade-off between conveying pseudo-resistance and preserving visual--motor consistency.
Supplementary visual cues can make a positional mismatch easier to interpret or reinforce resistance-related cues~\cite{BanUjitoko2018,LecuyerEtAl2008,FukushimaEtAl2013,UjitokoBan2021}, but they do not necessarily eliminate the mismatch.

Other approaches use visual motion to convey haptic sensations without changing how far the cursor travels for a given input.
For example, Watanabe showed that moving the background behind a cursor can elicit a pseudo-haptic sensation~\cite{Watanabe2013}. However, background-based cues may be difficult to associate independently with individual objects.
Yokosaka et al.\ demonstrated that the vertical drift of a noise pattern inside a horizontally moving cursor can induce perceived trajectory deviations and sensations of unintended force perpendicular to cursor movement~\cite{YokosakaEtAl2023ForceIllusion}.
Their study leaves open the question of whether motion of the cursor can also convey pseudo-resistance in the direction of dragging.

We propose using four-stroke apparent motion (4SAM) inside the cursor to convey resistance during dragging without introducing a positional mismatch.
Consider the bar in Fig.~\ref{fig:teaser}. When a bright bar appears first at one position and then slightly to its right, it typically appears to move rightward (forward phi).
If the bar changes from dark to bright during the same rightward shift, it can appear to move leftward (reversed phi)~\cite{Anstis1970,AnstisRogers1986,Wehrhahn2006}.

In 4SAM, forward phi and reversed phi transitions alternate to sustain apparent motion in one direction~\cite{AnstisRogers1986,MatherMurdoch1999}.
Each stroke is a transition from one luminance pattern to the next.
The pattern shifts in one direction with its contrast polarity preserved, then shifts back with its polarity reversed. Both steps can therefore appear to move in the direction of the first shift.
After two such round trips, the pattern returns to its initial position and contrast, and the cycle repeats.
In our implementation, the luminance of three regions inside the cursor (the center and two lateral edges) changes while their positions relative to the cursor remain fixed.
We call this implementation the \emph{4SAM stimulus}.
Fig.~\ref{fig:teaser} illustrates how we use the resulting apparent motion as a resistance cue.

The cursor follows the baseline input--position mapping independently of the apparent motion within it.
In particular, apparent motion opposing cursor movement may visually signal resistance to the user's action.

We evaluate the proposed method in a controlled 2D cursor manipulation task.
We use \emph{sequence repetition rate} to denote the number of complete four-state cycles per second (Hz) and \emph{operation speed} to denote the speed of the cursor as a whole on the screen (mm/s).
Specifically, we address the following two research questions.

\begin{itemize}

    \item \textbf{RQ1:} Can a 4SAM stimulus convey pseudo-resistance during active dragging without altering the baseline input--position mapping?

    \item \textbf{RQ2:} How does perceived resistance vary with the 4SAM repetition rate, the intended direction of apparent motion relative to cursor movement, and the target operation speed?
\end{itemize}

Experiment 1 estimates the C-D gain that produces perceived resistance equivalent to that induced by the 4SAM stimulus and examines the effect of sequence repetition rate on this resistance.
Experiment 2 compares the 4SAM stimulus with a non-directional Flicker control that reproduces the luminance cycle of the central region. We examine the effects of the intended direction of apparent motion and the target's operating speed on perceived resistance.
We also illustrate how the same principle can be applied to objects that must follow a prescribed path or retain their shape (Section~\ref{sec:applications}).

The main contributions of this study are as follows:

\begin{itemize}

    \item We introduce a pseudo-haptic resistance technique for cursor manipulation that uses 4SAM within the cursor while preserving the baseline input--position mapping.

    \item We quantify perceived resistance induced by the 4SAM stimulus using conventional C-D gain manipulation as a comparative scale. At 1, 2, and 3~Hz, the mean equivalent gains ranged from 0.801 to 0.865 and were all significantly below 1.0.

    \item We characterize the effects of intended 4SAM direction and operation speed on perceived resistance through comparisons with a non-directional Flicker control. For Opposite-direction 4SAM, the rate of choosing the 4SAM stimulus as more resistive than Flicker was significantly above chance at all six speeds (10--160~mm/s).

    \item We present six interactive web demonstrations that use 4SAM to suggest forces, compliance, and surface texture without changing the object's trajectory or shape.

\end{itemize}

\section{Related Work}
\subsection{Principles of Pseudo-Haptics}
Pseudo-Haptics alters haptic perception by manipulating visual feedback corresponding to sensorimotor input~\cite{Lecuyer2009,PuschLecuyer2011,UjitokoBan2021}.
Manipulations of displacement, speed, deformation, size, and other properties have presented resistance, mass, softness, and surface relief~\cite{LecuyerEtAl2004,LecuyerEtAl2008,IssartelEtAl2015,LiEtAl2019,KimuraNojima2012,ArgelaguetEtAl2013}.
Although the mechanism of Pseudo-Haptics is not fully understood, it has been explained in terms of multisensory integration of visual, tactile, and proprioceptive information, as well as inference of forces acting on an object from discrepancies between predicted and observed motion~\cite{TakamukuGomi2015,HiraoEtAl2024}.
From this perspective, visual motion opposing an intended action may be interpreted as a cue to a force resisting that action.

\subsection{Control-to-Display Gain and Visual--Motor Discrepancy}
Manipulation of the relationship between input and displayed displacement is a representative pseudo-haptic technique used to convey resistance, weight, and friction~\cite{LecuyerEtAl2004,Lecuyer2009,BanUjitoko2024}.
The control/display (C/D) ratio is conventionally defined as the ratio of control displacement to displayed displacement~\cite{DominjonEtAl2005}.
Other studies use its reciprocal, the control-to-display gain (C-D gain), to describe pointing movements and to manipulate perceived resistance~\cite{CasiezEtAl2008Gain,FeickEtAl2023TurnItUp}.
We follow this convention and define \(g=\Delta x_{\mathrm{display}}/\Delta x_{\mathrm{control}}\), where both displacements are expressed in the same screen coordinates.
Here, \(\Delta x_{\mathrm{control}}\) is the cursor displacement that the input would produce under the baseline mapping, so a gain of 1.0 preserves that mapping.
Gains below 1.0 reduce displayed displacement and can induce perceived resistance or heaviness, whereas gains above 1.0 amplify displayed displacement and have been used to induce perceived lightness~\cite{RicciEtAl2025,SamadEtAl2019Weight}.

Although larger deviations from the baseline gain can strengthen pseudo-haptic effects, they also introduce more pronounced visual--motor discrepancies.
Depending on the task, such discrepancies may cause discomfort or make it difficult to integrate visual and motor information as arising from a common cause~\cite{PuschLecuyer2011,HiraoEtAl2024,RietzlerEtAl2018}.
Previous approaches have addressed these limitations by visually connecting the finger and the manipulated object with a virtual string to make the positional mismatch easier to interpret~\cite{BanUjitoko2018}, or by using motion blur to reinforce resistance-related visual cues~\cite{FukushimaEtAl2013}.
However, these supplementary cues do not necessarily eliminate the underlying positional mismatch.

In contrast, Watanabe demonstrated that background motion can induce pseudo-haptic sensations without altering the cursor's position mapping~\cite{Watanabe2013}.
While this approach avoids positional offsets, background-based motion cues may be difficult to associate independently with individual objects.
Yokosaka et al.\ localized the motion cue by placing a moving noise pattern inside the cursor~\cite{YokosakaEtAl2023ForceIllusion}.
In their second experiment, the noise drifted vertically as participants moved the cursor horizontally, with no added displacement of the cursor itself.
Participants reported that the path appeared to bend and that they felt a force perpendicular to their movement.

\begin{figure*}[!t]
    \centering
    \includegraphics[width=0.98\linewidth]{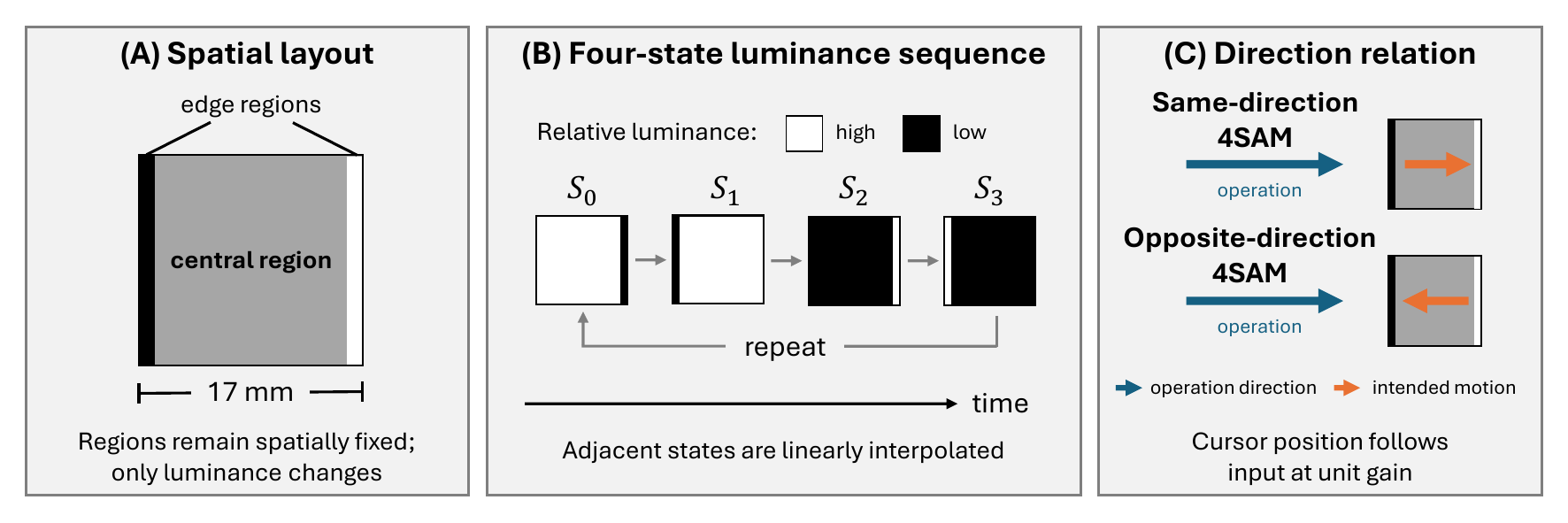}
    \caption{Design of the 4SAM stimulus and direction conditions. (A) Spatial layout: a 17-mm square cursor divided into a central region and two 0.68-mm-wide lateral edge regions. (B) The four relative-luminance states of one complete 4SAM cycle. Adjacent states were linearly interpolated, and the sequence was repeated. The grayscale levels are schematic rather than actual luminance values. (C) In Same-direction 4SAM, the intended apparent motion (orange) matches cursor movement (blue). In Opposite-direction 4SAM, it opposes cursor movement. The baseline input--position mapping is preserved at a C-D gain of 1.0, and the 4SAM stimulus introduces no additional displacement of the cursor or its constituent regions.}
    \label{fig:rp-stimulus-design}
\end{figure*}

\subsection{Reversed Phi and Four-Stroke Apparent Motion}
Under suitable spatiotemporal conditions, reversing the contrast polarity of a displaced pattern can make it appear to move opposite to its displacement. This effect is known as reversed phi~\cite{Anstis1970,AnstisRogers1986,Wehrhahn2006}.
Anstis and Rogers reported sustained unidirectional apparent motion from an oscillating four-state positive--negative pattern~\cite{AnstisRogers1986}.
In 4SAM, shifts that preserve contrast polarity (forward phi) alternate with return shifts that reverse it (reversed phi), so both can produce apparent motion in the same direction without net displacement~\cite{AnstisRogers1986,MatherMurdoch1999}.
A related implementation produces the sequence by modulating the luminance of adjacent regions of the stimulus with phase differences~\cite{MatherMurdoch1999}.
Whether reversed phi is perceived depends on temporal frequency, spatial configuration, contrast, and viewing conditions, among other factors~\cite{AdelsonBergen1985,Wehrhahn2006,MatherMurdoch1999,FlynnShapiro2018,ChallinorMather2010}.

Nakamura showed that 4SAM can induce vection, a sensation of self-motion, even without continuous displacement of the pattern~\cite{Nakamura2024}.
When the pattern is confined to a cursor, the question shifts from the observer's sense of self-motion to the resistance felt when moving the cursor.
It remains unclear whether 4SAM can convey such resistance and whether its direction relative to the drag matters.

\section{Proposed Method}\label{sec:proposed-method}
The proposed method embeds a 4SAM stimulus within the manipulated cursor.
We updated the cursor position from mouse input at a C-D gain of 1.0 and rendered the pattern in the cursor's local coordinate system.
We hypothesized that apparent motion opposing cursor movement would serve as a visual resistance cue.

The cursor was 17~mm square, based on a drag target used in a touchscreen experiment on Pseudo-Haptics~\cite{BanUjitoko2018}.
As shown in Fig.~\ref{fig:rp-stimulus-design}(A), we divided the cursor into a central region and two lateral edge regions.
We varied only the grayscale value of each region over time while keeping its position fixed relative to the cursor.

Flynn and Shapiro showed that modulating luminance along very thin edges can produce apparent motion in a stationary figure~\cite{FlynnShapiro2018}.
To choose an edge width for a moving cursor, we informally compared several widths during dragging.
Thinner edges appeared to produce smoother motion, but we were concerned that very thin edges might be difficult to see during movement.
To keep the edges as narrow as possible while maintaining visibility, we set each edge to 0.68~mm (4\% of the cursor width).

Fig.~\ref{fig:rp-stimulus-design}(B) shows the four states $S_0$--$S_3$ of the 4SAM sequence based on Mather and Murdoch~\cite{MatherMurdoch1999}.
Each state specifies the grayscale values of the left edge, center, and right edge, in that order.
We use 0 for black (RGB: 0, 0, 0) and 1 for white (RGB: 255, 255, 255).
For one orientation, the values for $S_0$ through $S_3$ were \((1,1,0)\), \((0,1,1)\), \((0,0,1)\), and \((1,0,0)\), respectively.
The \(S_0\to S_1\) and \(S_2\to S_3\) transitions preserve contrast polarity (forward phi), whereas the \(S_1\to S_2\) and \(S_3\to S_0\) transitions reverse it (reversed phi).
The polarity reversal on each return shift makes all four transitions favor the same direction of apparent motion without translating any region within the cursor.

At a sequence repetition rate of \(f\)~Hz, each of the four transitions lasted \(1/(4f)\)~s.
The program that sets the cursor's pixel values (the shader) linearly interpolated the RGB values between successive states, including the transition from $S_3$ back to $S_0$.
The interpolated values were presented at the 60-Hz display updates.
This procedure specifies the digital display values. The corresponding output luminance depends on the display response.
We used gradual transitions (dissolves) because they can produce stronger reversed phi effects than abrupt transitions (straight cuts)~\cite{RogersEtAl2019}.
Dissolves have also been reported to produce a slow apparent glide rather than the sharp apparent jump associated with cuts~\cite{AnstisRogers1986}.

Rotating the pattern by \(180^\circ\) reverses the intended apparent-motion direction.
The orange arrows in Fig.~\ref{fig:rp-stimulus-design}(C) show the intended direction of apparent motion relative to cursor movement. We call the two conditions Same-direction 4SAM (Same) and Opposite-direction 4SAM (Opposite).
These labels describe the stimulus settings regardless of which direction, if any, participants perceived. The edge width and temporal phase relationships between regions were held constant across 4SAM conditions, apart from this spatial reversal.

We selected 2~Hz as the reference repetition rate based on the 2-Hz modulation used by Flynn and Shapiro~\cite{FlynnShapiro2018} and our preliminary observations of directional apparent motion.
Experiment 1 set the intended apparent-motion direction opposite to cursor movement and varied the sequence repetition rate (1, 2, and 3~Hz).
Experiment 2 fixed the repetition rate at 2~Hz and varied the target operation speed and intended apparent-motion direction.
Other stimulus properties that might affect the perception of apparent motion were not manipulated independently~\cite{Wehrhahn2006,MatherMurdoch1999,ChallinorMather2010}.

\section{Experiment 1: Quantifying 4SAM-Induced Resistance Using C-D Gain}

\begin{figure*}[!t]
    \centering
    \subfloat{\includegraphics[width=0.32\textwidth]{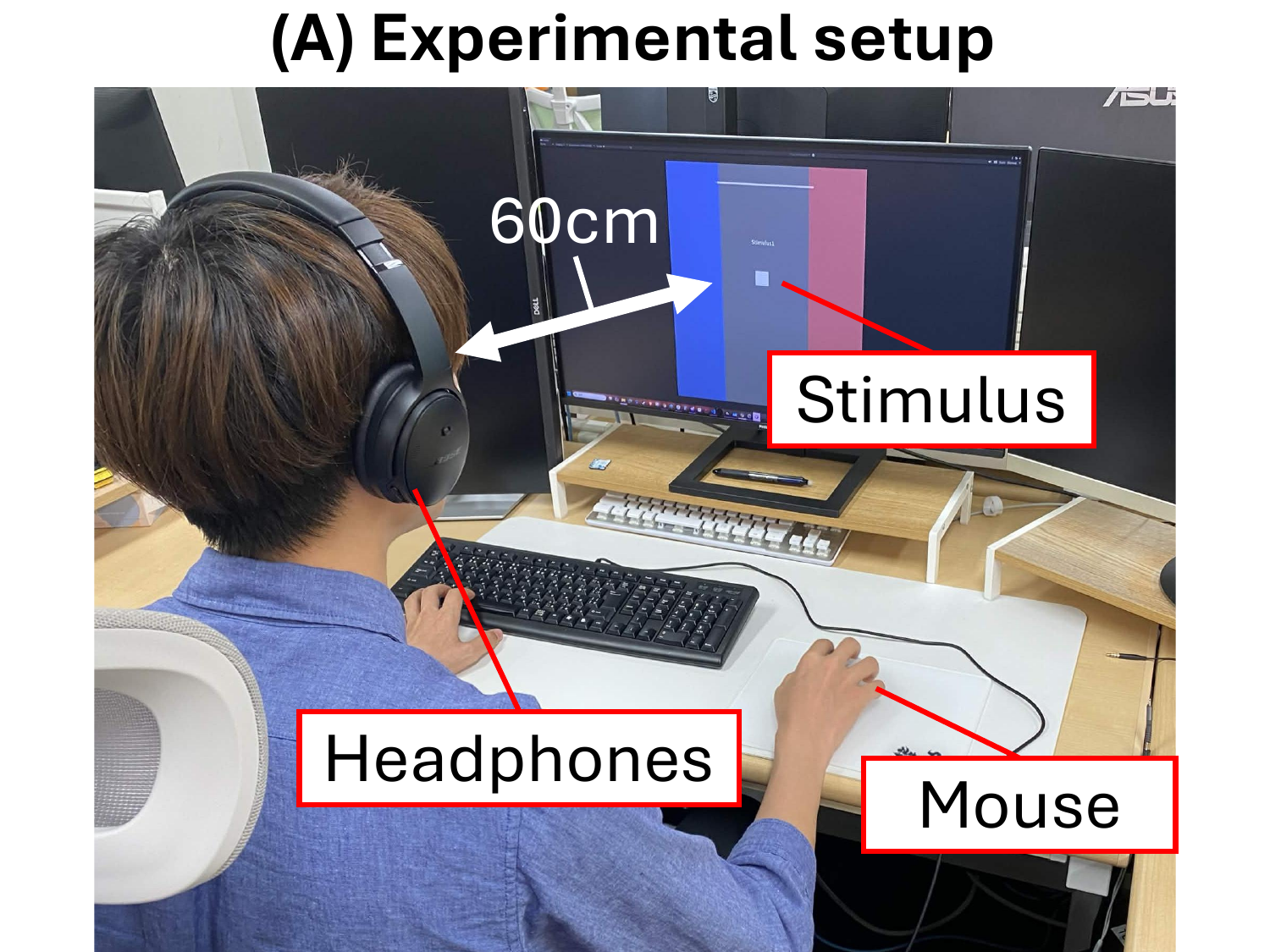}}
    \hfil
    \subfloat{\includegraphics[width=0.32\textwidth]{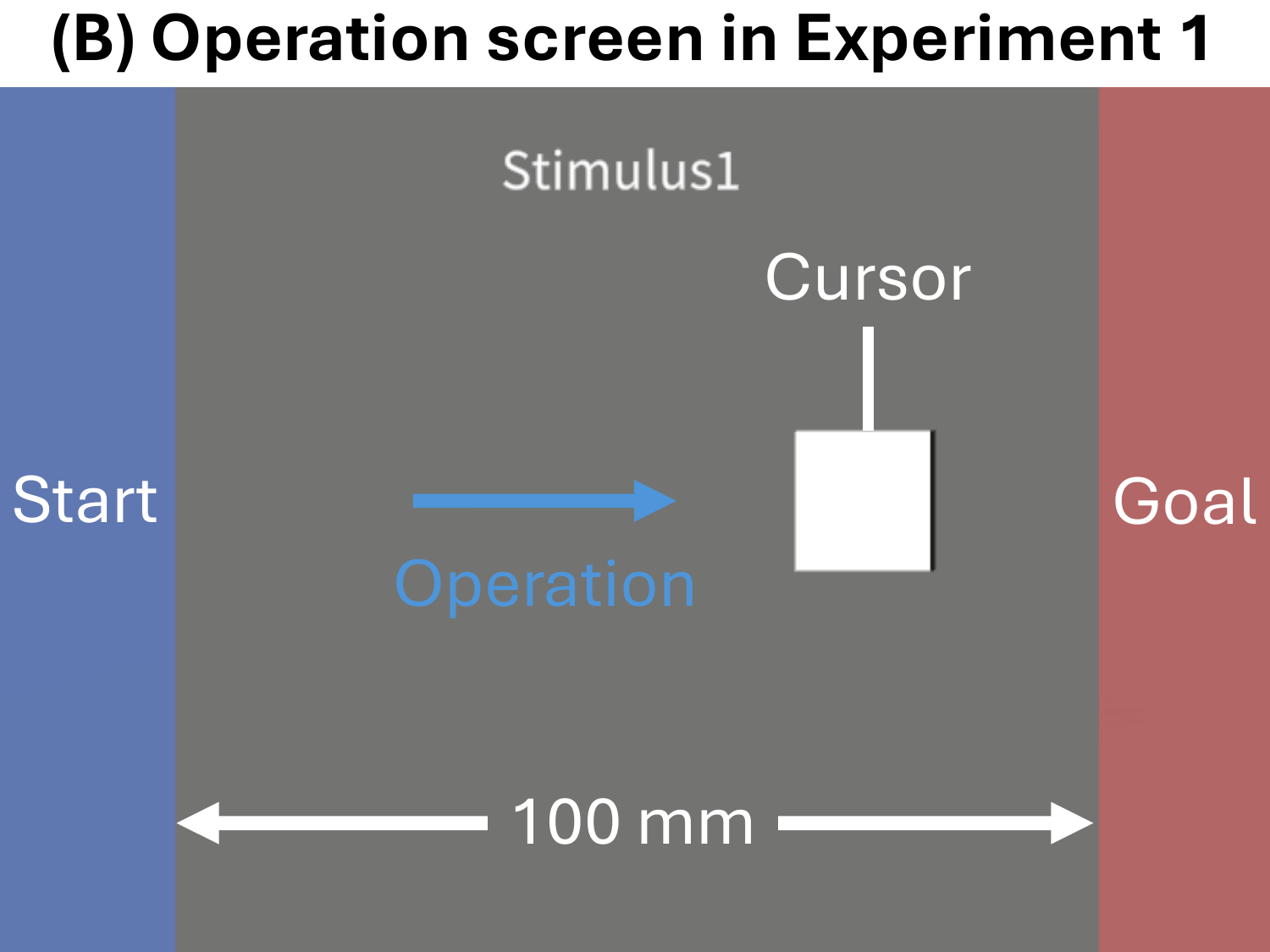}}
    \hfil
    \subfloat{\includegraphics[width=0.32\textwidth]{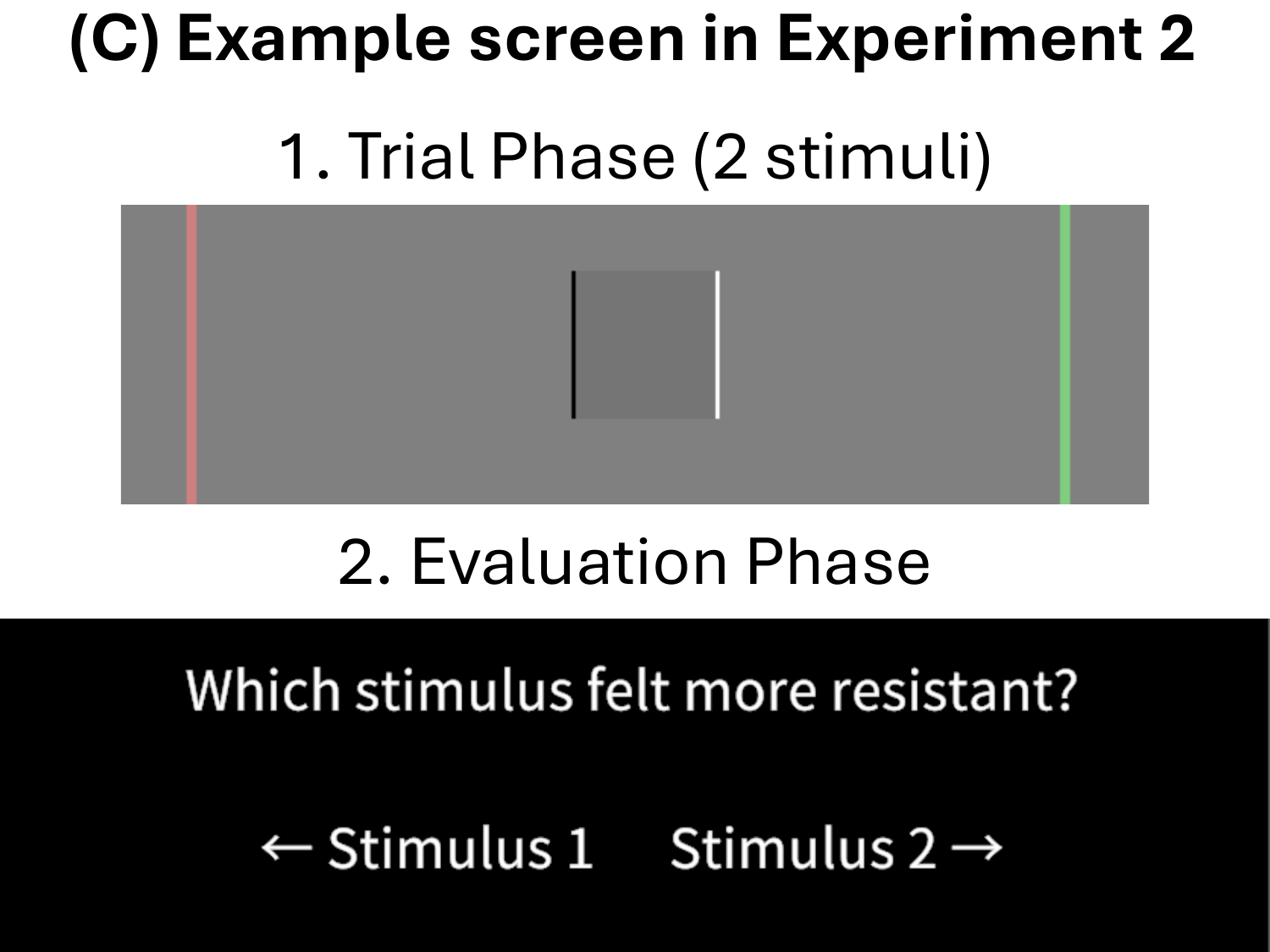}}
    \caption{Overview of the experimental setup and task screens. (A) A participant moved the custom cursor with a mouse while seated approximately 60~cm from the display. (B) Example task screen in Experiment 1, in which a cursor containing the 4SAM stimulus was moved horizontally between the start and goal positions. (C) Example task screen in Experiment 2, in which the 4SAM stimulus and Flicker control were presented sequentially and compared in a two-alternative forced-choice task.}
    \label{fig:experiment-overview}
\end{figure*}

We first asked whether a cursor would feel harder to drag if the pattern inside it appeared to move.
To quantify perceived resistance, we fixed the C-D gain of the cursor containing the 4SAM stimulus (the 4SAM cursor) at 1.0 and varied the gain of a plain cursor.
We posed the following two research questions.
\begin{itemize}
    \item \textbf{E1-RQ1:} What C-D gain produces perceived resistance equivalent to that induced by a 4SAM stimulus?
    \item \textbf{E1-RQ2:} Does the strength of perceived resistance vary with the 4SAM repetition rate?
\end{itemize}

Prior work has used gain manipulation as a common scale for comparing different pseudo-haptic stimuli~\cite{Lecuyer2009,BanUjitoko2024,HiraoEtAl2024,HiraoEtAl2023MovePush}.
To address E1-RQ1, we estimated the point of subjective equality (PSE), the C-D gain at which a plain comparison cursor and the 4SAM cursor were judged equally resistive.
A PSE below 1.0 would indicate greater perceived resistance for the 4SAM cursor than for a plain cursor at a C-D gain of 1.0.

To address E1-RQ2, we focused on sequence repetition rate because it offers a potential means of modulating perceived resistance without changing cursor shape, spatial configuration, or the baseline input--position mapping.
We therefore kept the spatial configuration constant, set the intended apparent-motion direction opposite to cursor movement, and varied the repetition rate across three levels (1, 2, and 3~Hz).

\subsection{Participants}
Twenty-eight participants (23 men and 5 women; M\(_{age}\) = 24.00 years, SD = 1.56) were recruited through university email.
The target sample size was determined by an a priori power analysis using G*Power for the within-participant main effect of 4SAM repetition rate in a one-way repeated-measures analysis of variance (ANOVA)~\cite{FaulEtAl2007}.
Although prior C-D gain work reported a large effect~\cite{BanUjitoko2024}, we conservatively assumed a medium effect of $f=.25$ because the stimulus principle and outcome differed~\cite{Cohen1988}.
With $\alpha=.05$, $1-\beta=.80$, three levels, a correlation of $.50$ between measurements, and $\epsilon=1.0$, the required sample size was 28.

\subsection{Apparatus and Stimuli}
Unless otherwise stated, spatial dimensions and cursor speeds are expressed in mm and mm/s, respectively, rather than pixels and pixels/frame, to facilitate comparison across displays with different pixel densities and refresh rates.
The experiment was implemented in Unity 2022.3.62f1 using a 27-inch, $2560\times1440$-pixel, 60-Hz display and a Logicool G304 mouse.
Participants sat at a viewing distance of approximately 60~cm from the display.
The mouse was set to 800 dots per inch and a polling rate of 125~Hz, and operating system (OS) pointer acceleration was disabled.
The background was \texttt{\#808080} (RGB: 128, 128, 128).
The OS cursor was hidden during the experiment.
Only the square cursor rendered by the experimental software, hereafter referred to as the cursor, was visible.
Participants wore noise-canceling headphones (Bose QuietComfort) in a normally illuminated laboratory.
Fig.~\ref{fig:experiment-overview}(A) shows the apparatus and participant arrangement, and Fig.~\ref{fig:experiment-overview}(B) shows an example Experiment 1 task screen.

Both the 4SAM and C-D gain stimuli were presented using a 17-mm square cursor~\cite{BanUjitoko2018}, with a horizontal movement distance of 100~mm.
The 4SAM stimulus used the sequence described in Section~\ref{sec:proposed-method}, with the intended apparent-motion direction set opposite to cursor movement.
The edge width was 0.68~mm, and the spatial configuration and four-state sequence were held constant across repetition rates.

The C-D gain comparison stimulus was a uniform white cursor (\texttt{\#FFFFFF}; RGB: 255, 255, 255) with no luminance modulation.
For a Unity mouse-axis input sample \(u\), the software applied a baseline sensitivity factor of 8, yielding a baseline displacement of \(8u\) pixels.
The displayed cursor displacement was obtained by multiplying this baseline displacement by the C-D gain \(g\), resulting in \(8gu\) pixels before conversion to rendering coordinates.
The same baseline sensitivity was used for the 4SAM reference, the C-D gain comparison stimulus, and practice trials.
The 4SAM reference was always presented at a C-D gain of 1.0.
This value preserves the baseline input--position mapping established by the software. It does not imply equal physical displacements of the hand and the cursor.

\subsection{Conditions}
The experiment used a single-factor within-participant design with the 4SAM repetition rate as the independent variable.
As described in Section~\ref{sec:proposed-method}, 2~Hz was selected as the reference repetition rate.
We tested three repetition rates (1, 2, and 3~Hz) equally spaced around the reference rate.
Preliminary stimulus checks indicated that the intended apparent motion could be perceived at all three rates.

Each participant completed three blocks, one for each repetition rate, with block order counterbalanced across participants.
Within each block, we alternated trials between two one-up/one-down adaptive staircases to concentrate measurements near the PSE, where each stimulus has a 50\% chance of being judged more resistive~\cite{Levitt1971}.
The ascending staircase started at a C-D gain of 0.2 and the descending staircase at 1.8.
These limits were symmetric about 1.0 and allowed both reduced and amplified displayed displacement.

\subsection{Task}
In each trial, participants moved the cursor from left to right twice, once with the 4SAM stimulus (Reference) and once with the C-D gain comparison stimulus (Test), in random order.
For each movement, they were asked to cover 100~mm in approximately 4~s (25~mm/s) at the pace they had learned during metronome practice.
During practice, they were instructed to start on the first beat, pass the midpoint on the second, and reach the goal on the third.
After both movements, participants indicated in a two-alternative forced-choice (2AFC) task whether the second stimulus (Stimulus~2) felt more or less resistive than the first (Stimulus~1).
We used the presentation order to determine whether the participant had judged the Test more resistive than the Reference.

Within each staircase, we increased the C-D gain when the Test was judged more resistive than the Reference and decreased it when the Test was judged less resistive.
We limited gain updates to the range of 0.2--1.8 by setting values outside this range to the nearest bound (clamping).
If a response called for a further decrease at 0.2 or a further increase at 1.8, we presented the same gain (0.2 or 1.8, respectively) on the next trial of that staircase.
A reversal was defined as a change in the response-indicated direction of gain adjustment between consecutive trials within the same staircase.
Reversals were detected before clamping, and the gain before the update was recorded as the reversal value.
Clamping itself did not constitute a reversal or alter the response-indicated direction.
The initial step size was 0.4 and was halved after every two reversals, resulting in successive step sizes of 0.4, 0.2, and 0.1.
Each staircase terminated after six reversals.
To limit participant burden in cases of nonconvergence, the two staircases within each block were capped at 50 trials in total.

\subsection{Procedure}
The experiment was conducted in a university laboratory with approval from the institutional ethics review board (NAIST, 2025-I-37).
After providing informed consent and receiving an explanation of the task and response method, participants practiced moving the cursor at the target operation speed.
During the initial practice, a visual speed guide moved automatically from the start to the goal at the target speed, accompanied by metronome beats.

Participants then completed one block at each of the three repetition rates. Block order was counterbalanced across participants, and participants could take breaks as needed.
During the experimental trials, participants were asked to maintain the practiced pace without the visual speed guide or metronome beats.
Before the first experimental trial and after every five trials, participants practiced the movement once at a C-D gain of 1.0 with only the metronome as a pacing cue.
These practice movements were not recorded.
Because the primary focus of Experiment 1 was 4SAM-induced resistance rather than its dependence on operation speed, we did not impose strict speed constraints.
This also allowed us to examine potential changes in operation speed associated with the 4SAM stimulus without removing such changes through speed-based trial repetition or exclusion.
Cursor trajectories were recorded throughout all experimental trials for subsequent analysis.

After completing all three blocks, participants viewed a 2-Hz 4SAM stimulus configured to evoke leftward apparent motion, presented once for 5~s as a manipulation check.
Participants then moved a response cursor from the center of a circular response area to indicate the perceived direction and speed of motion.
The response ended when the cursor reached the circular boundary or when 5~s had elapsed.
Participants who perceived no motion could end the check without moving the response cursor.
At the end of the experiment, each participant received a JPY~1,000 gift card.

\subsection{Measurements}
The primary outcome was the C-D gain at the PSE for each 4SAM repetition rate.
For each participant and repetition rate, the PSE was calculated as the mean of the last two reversal values from each of the two staircases (four values in total).
A PSE below 1.0 indicates that the comparison cursor had to move less for the same input to match the perceived resistance of the 4SAM cursor.

The number of trials per block and the number of reversals in each staircase were recorded as descriptive measures of staircase completion.
We also checked whether the combined limit of 50 trials per block was reached.

The post-experiment manipulation check was conducted to assess whether the 4SAM stimulus elicited apparent motion in the intended direction.
The reported motion direction was determined from the final position of the response cursor relative to its starting position, regardless of whether the response ended at the circular boundary or at the time limit.
Angles were measured clockwise from screen up, with the intended leftward direction corresponding to \(270^\circ\).
As this check consisted of only a single presentation, it was treated as a descriptive assessment of directional motion perception rather than a quantitative measure of illusion strength.
Response-cursor speed was summarized descriptively in the Supplemental Material.
The manipulation check was not used as an exclusion criterion for the primary PSE analysis.

Cursor trajectories were recorded throughout all experimental trials with a nominal sampling interval of 20~ms to characterize on-screen cursor speeds and examine whether they varied across 4SAM repetition rates.
To avoid confounding the speed comparison with the adaptively varying gains of the comparison stimulus, we analyzed movements of the 4SAM reference presented at a C-D gain of 1.0.
For each movement, path speed was calculated by dividing the cumulative distance between successive retained cursor positions by the elapsed time between the first and last retained samples.
Elapsed times were calculated using the actual logged timestamps rather than the nominal sampling interval.
Speeds were converted from world units to screen mm/s using the nominal 100-mm start-to-goal distance and the reconstructed span in logged world coordinates for each participant.
We averaged path speeds within each participant and repetition rate.
The Supplemental Material provides details of trajectory preprocessing and coordinate conversion, along with net horizontal speeds for comparison with the 25~mm/s target.

\subsection{Hypotheses}
We formulated the following hypotheses for E1-RQ1 and E1-RQ2.
\begin{itemize}
    \item \textbf{H1-1:} A 4SAM stimulus produces pseudo-haptic resistance during cursor movement.
    \item \textbf{H1-2:} Within 1--3~Hz, the PSE decreases as the 4SAM repetition rate increases.
\end{itemize}

H1-1 predicts a mean PSE below 1.0 at each repetition rate because a plain cursor would need a lower C-D gain to match the resistance conveyed by the 4SAM cursor.
Anstis and Rogers reported that four-stroke gratings appeared to drift faster as the cycle rate increased from 0.5 to 2~Hz~\cite{AnstisRogers1986}.
We reasoned that faster apparent motion against the drag might strengthen pseudo-resistance. This led us to predict a lower PSE at higher repetition rates (H1-2).

\subsection{Results}
All 28 participants were included in the primary analysis, with no staircase series excluded.
Participants completed 60--96 trials each, yielding 2,083 responses across 168 staircases.
The number of trials per block ranged from 18 to 39, and no block reached the 50-trial limit.
Clamping left the C-D gain unchanged on 14 trials across 11 staircases.
In all 11, the adjustment direction subsequently reversed and the gain was updated away from the bound.
All 168 staircases reached six reversals, so we could calculate every participant's PSE at each repetition rate.

We conducted exploratory two-sided \(t\) tests to compare PSEs with a C-D gain of 1.0 and across repetition rates.
Effect sizes are reported as Cohen's \(d_z\), calculated using deviations from the reference value for the one-sample tests and within-participant differences for the paired tests.
All reported 95\% confidence intervals (CIs) were two-sided and unadjusted for multiple comparisons.

\subsubsection{PSE Relative to a C-D Gain of 1.0}
\begin{figure}[!t]
    \centering
    \includegraphics[width=0.88\linewidth,keepaspectratio]{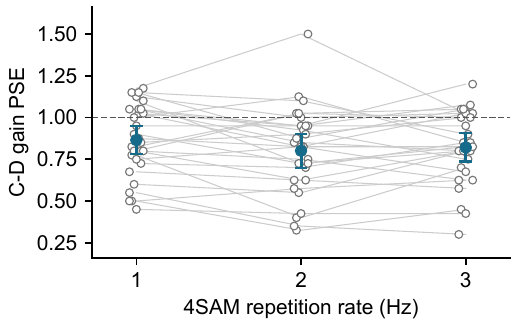}
    \caption{C-D gain PSEs across 4SAM repetition rates (\(n=28\)).
    Filled points show means with unadjusted 95\% confidence intervals.
    Open points show individual PSEs, and gray lines connect measurements from the same participant.
    The dashed line denotes a C-D gain of 1.0.}
    \label{fig:exp1-pse}
\end{figure}

Fig.~\ref{fig:exp1-pse} shows participant-level PSE distributions by 4SAM repetition rate.

Mean PSE was 0.865 (SD = 0.216, 95\% CI [0.781, 0.949]) at 1~Hz, 0.801 (SD = 0.262, 95\% CI [0.699, 0.903]) at 2~Hz, and 0.821 (SD = 0.217, 95\% CI [0.736, 0.905]) at 3~Hz.

To assess H1-1, we compared participants' PSEs at each repetition rate with a C-D gain of 1.0 using one-sample \(t\) tests.
Mean PSE was significantly below 1.0 at each repetition rate after Holm correction across the three tests.
At 1~Hz, \(t(27)=-3.30\), \(p_{\mathrm{Holm}}=.003\), and \(d_z=-0.624\).
At 2~Hz, \(t(27)=-4.02\), \(p_{\mathrm{Holm}}<.001\), and \(d_z=-0.759\).
At 3~Hz, \(t(27)=-4.37\), \(p_{\mathrm{Holm}}<.001\), and \(d_z=-0.827\).

\subsubsection{PSE Across 4SAM Repetition Rates}
We compared PSEs for the three pairs of repetition rates using paired \(t\) tests with Holm correction.
None of the three differences was significant after correction.
We calculated each difference by subtracting the PSE at the higher repetition rate from that at the lower rate.
The mean difference between 1 and 2~Hz was 0.064 (95\% CI [0.0001, 0.1284]), \(t(27)=2.06\), \(p_{\mathrm{Holm}}=.149\), and \(d_z=.388\).
Between 1 and 3~Hz, the mean difference was 0.045 (95\% CI [\(-0.015\), 0.105]), \(t(27)=1.52\), \(p_{\mathrm{Holm}}=.278\), and \(d_z=.288\).
Between 2 and 3~Hz, it was \(-0.020\) (95\% CI [\(-0.087\), 0.047]), \(t(27)=-0.60\), \(p_{\mathrm{Holm}}=.553\), and \(d_z=-.114\).
The Supplemental Material reports the overall effect of repetition rate from the repeated-measures ANOVA.

\subsubsection{Measured Cursor Speed by Repetition Rate}
All 2,083 presentations of the 4SAM reference were retained for the cursor-speed analysis (662, 710, and 711 at 1, 2, and 3~Hz, respectively).
Across participants, mean path speeds were 26.62 (SD = 7.51, 95\% CI [23.71, 29.53]), 28.21 (SD = 9.17, 95\% CI [24.66, 31.77]), and 27.29~mm/s (SD = 6.64, 95\% CI [24.71, 29.86]) at 1, 2, and 3~Hz, respectively.
We compared participant-level mean path speeds using three exploratory two-sided paired \(t\) tests.
None of the three differences was significant after Holm correction across the three pairs of repetition rates (Table~\ref{tab:exp1-speed}).

\begin{table}[!t]
    \caption{Pairwise Differences in Path Speed for the 4SAM Reference (mm/s on the Display, \(n=28\))}
    \label{tab:exp1-speed}
    \centering
    \begin{tabular}{@{}lrrrr@{}}
        \toprule
        Contrast & Mean diff. & 95\% CI & \(d_z\) & \(p_{\mathrm{Holm}}\)\\
        \midrule
        1--2 Hz & \(-1.59\) & [\(-3.22\), 0.04] & \(-0.378\) & .166\\
        1--3 Hz & \(-0.67\) & [\(-2.33\), 0.99] & \(-0.156\) & .803\\
        2--3 Hz & \(0.92\) & [\(-1.30\), 3.15] & \(0.161\) & .803\\
        \bottomrule
    \end{tabular}\par
    \smallskip
    \raggedright
    Each difference is the mean path speed at the lower repetition rate minus that at the higher rate.
    Confidence intervals are unadjusted.
\end{table}

\subsubsection{Post-Experiment Direction Check}
In the post-experiment direction check, two of 28 participants reported no motion.
For the remaining 26, the circular mean of the reported directions was \(273.9^\circ\) (circular SD = \(26.5^\circ\)), consistent descriptively with the intended leftward direction (\(270^\circ\)).

As an exploratory sensitivity analysis, we repeated the comparisons with 1.0 for the 26 participants who reported motion, again applying Holm correction across the three repetition rates.
Mean PSEs were 0.862 (95\% CI [0.772, 0.951]), 0.797 (95\% CI [0.688, 0.906]), and 0.813 (95\% CI [0.729, 0.898]) at 1, 2, and 3~Hz, respectively.
All three means remained significantly below 1.0 (\(p_{\mathrm{Holm}}=.004\), \(.002\), and \(<.001\), respectively, with corresponding \(d_z\) values of \(-0.624\), \(-0.750\), and \(-0.894\)).

\subsection{Discussion}
\subsubsection{4SAM-Induced Resistance on the C-D Gain Scale}
Consistent with H1-1, mean PSEs were significantly below 1.0 at all three repetition rates.
These findings indicate that the 4SAM cursor can produce greater perceived resistance than a plain cursor at the same C-D gain of 1.0 while preserving the baseline input--position mapping.
The resistance conveyed by the 4SAM stimulus at 1, 2, and 3~Hz matched that of a plain cursor at mean C-D gains of 0.865, 0.801, and 0.821, respectively.

In the post-experiment check, the circular mean of the reported directions was close to \(270^\circ\), providing descriptive support for the intended leftward apparent motion at 2~Hz.
However, the cursor remained stationary during the post-experiment check, whereas participants actively moved it during the main task.
Moving the cursor to the right may have influenced the perceived direction of motion within it.
The check alone therefore cannot establish whether participants perceived the intended leftward motion while dragging.
Repeated rightward cursor movements during the main task may also have influenced the directions participants later reported in the check.

\subsubsection{Resistance Across the Tested Repetition Rates}
We detected no significant effect of 4SAM repetition rate on PSE.
Mean PSE decreased from 1 to 2~Hz and rose slightly at 3~Hz. This pattern did not support the monotonic decrease predicted by H1-2.
The exploratory cursor-speed analysis detected no significant differences in path speed across repetition rates, providing no evidence of systematic speed differences that could account for the observed PSE pattern.

One possible explanation is that the repetition rate had only a small effect on perceived resistance over the tested range.
Anstis and Rogers~\cite{AnstisRogers1986} found that four-stroke gratings appeared to drift faster at higher cycle rates.
Even if participants perceived a similar increase in the pattern's speed within the cursor, they may not have experienced greater resistance.

The overall movement of the cursor may also have influenced the perception of apparent motion within it.
Participants dragged the cursor to the right while viewing a pattern designed to evoke leftward apparent motion.
Differences in the apparent speed of the pattern across the three repetition rates may therefore have been harder to distinguish during active manipulation.

Experiment 1 quantified the resistance induced by the full 4SAM stimulus at a target operation speed of 25~mm/s.
However, it did not distinguish the contribution of directional apparent motion from that of periodic luminance changes.
It also left open whether the cue would persist at other operation speeds.

\section{Experiment 2: Effects of Intended 4SAM Direction and Cursor Speed}
We next asked whether users would feel less resistance from the 4SAM stimulus when dragging faster.
At higher operation speeds, fewer 4SAM cycles occur over the same distance.
At each speed, we compared a 2-Hz 4SAM stimulus with a non-directional Flicker control that reproduced the luminance cycle of the cursor's central region.
Our primary aim was to estimate a speed threshold for Opposite-direction 4SAM.

We included Same-direction 4SAM to explore whether perceived resistance depended on the intended direction of apparent motion relative to cursor movement.
A difference between the two directions would provide complementary evidence for the contribution of directional apparent motion to perceived resistance.
Given that the primary focus of Experiment 2 was operation speed, we treated the effect of intended 4SAM direction and its interaction with speed as exploratory.

The RQs were as follows.
\begin{itemize}
    \item \textbf{E2-RQ1:} How fast can users drag before the resistance advantage of Opposite-direction 4SAM over Flicker weakens?
    \item \textbf{E2-RQ2 (exploratory):} Do perceived resistance and its speed dependence differ between the two 4SAM direction conditions?
\end{itemize}

\subsection{Participants}
Twenty-four participants (17 men and 7 women; \(M_{age}=23.71\) years, \(SD=1.16\)) were recruited at the university, and all were included in the analysis.
The sample size was determined based on counterbalancing requirements and the feasibility of conducting the planned repeated trials.
With 24 participants, each of the six sequences of the cyclic Latin square was assigned to four participants.
An a priori power analysis was not conducted because no directly comparable effect-size estimates were available for the expected changes in 4SAM choice probability across operation speeds.
The PSE-based effect sizes obtained in Experiment 1 were not directly transferable to this binary choice outcome.

\subsection{Apparatus and Stimuli}
The apparatus, viewing environment, cursor size, and horizontal movement distance were identical to those in Experiment 1.
The C-D gain was fixed at 1.0 throughout Experiment 2, ensuring that all stimuli shared the same baseline input--position mapping.
Fig.~\ref{fig:experiment-overview}(C) shows an example screen.

We compared the 4SAM stimulus from Experiment 1 with the Flicker control.
The sequence repetition rate was fixed at 2~Hz.
The intended apparent-motion direction was reversed by rotating the stimulus by $180^\circ$ in the screen plane.
The Flicker control removed the lateral edge regions that generate directional apparent motion in the 4SAM stimulus.
It was implemented using the same shader with the lateral edge widths set to zero.
The control reproduced the luminance cycle of the central region of the 4SAM stimulus at the same repetition rate and was designed to produce no directional internal motion.

\subsection{Experimental Design and Conditions}
The experiment used a \(6 \times 2\) within-participant design with six target operation speeds (10, 25, 50, 80, 120, and 160~mm/s) and two intended directions of apparent motion relative to cursor movement (Same-direction 4SAM and Opposite-direction 4SAM).
Operation speed was manipulated by varying the target movement time while keeping the horizontal movement distance constant at 100~mm.
The target movement times were 10.0, 4.0, 2.0, 1.25, 0.833, and 0.625~s, respectively.
This approach allowed us to systematically vary the target operation speed while maintaining the same movement geometry across conditions.
Every participant experienced all 12 conditions.

We based the speed range on cursor speeds used in prior work~\cite{KawabeEtAl2021}.
Assuming a 24-inch, $1920\times1080$-pixel display at 60~Hz, the speeds of 2, 4, and 6~pixels per display frame used in that study correspond to approximately 33, 66, and 100~mm/s, respectively.
In a pilot evaluation with three people over 20--120~mm/s, the proportion of trials in which Opposite-direction 4SAM was judged more resistive than the Flicker control tended to decline at higher speeds but did not approach 0.5 at 120~mm/s or 1.0 at 20~mm/s.
To capture a broader range of choice probabilities, we therefore extended the speed range to 10~mm/s at the low end and 160~mm/s at the high end.
The six speed levels included the target speed of 25~mm/s used in Experiment 1.
Pilot data were used only for condition selection and were not included in the subsequent analysis.

Trials were grouped into blocks by target operation speed, and the six speed-block orders were counterbalanced across participants using a cyclic Latin square.
Same- and Opposite-direction 4SAM trials were intermixed within each block.
Cursor movement direction (leftward/rightward) and stimulus presentation order were randomized.

The main task comprised 12 repetitions per condition, six with leftward and six with rightward cursor movement.
This yielded 24 main trials per speed block and 144 planned main trials per participant.
Each condition also included one questionnaire-only trial, bringing the planned total to 156 trials per participant.

\subsection{Task}
We used the method of constant stimuli. The target speeds and the number of repetitions were set in advance and did not depend on the resistance judgments.
In each main trial, participants moved the cursor once with the 4SAM stimulus and once with the Flicker control, in random order.
The target speed and movement direction were the same for the first presentation (Stimulus~1) and the second (Stimulus~2).
For each stimulus, participants pressed the space bar and used four metronome clicks to pace the 100-mm movement from the start to the goal.
The clicks were scheduled at movement onset, one-third and two-thirds of the target movement time, and the target completion time.
A cursor movement was considered valid when its mean speed was within $\pm20\%$ of the target speed.
If both movements were valid, participants chose which stimulus felt more resistive (Stimulus~1 or Stimulus~2) in a two-alternative forced-choice (2AFC) task.

In questionnaire-only trials, participants provided two subjective ratings immediately after each stimulus instead of making a 2AFC response.
Perceived resistance was rated on a visual analogue scale (VAS) from 0 (very strong resistance) to 100 (very weak resistance).
The direction of any perceived motion independent of the participant's own cursor movement was rated on a seven-point scale from 1 (far left), through 4 (no spontaneous motion), to 7 (far right).

\subsection{Procedure}
The location, ethics approval, informed-consent process, and compensation procedure were the same as in Experiment 1.
At the beginning of each speed block, participants practiced moving the cursor at the target operation speed.
They first observed a visual guide moving at the target speed and then practiced moving the cursor with and without the guide.
The same speed criterion applied during practice and the experimental trials.
This tolerance was informed by prior work on temporal-error tolerance in time-constrained trajectory tasks~\cite{ZhouEtAl2009} and was intended to balance speed control and task burden.
At each practice stage, participants were required to complete two valid movements in each cursor movement direction.
On-screen feedback indicated whether the cursor movement was too fast, too slow, or within the permitted range.

If either cursor movement fell outside the permitted speed range, no 2AFC response was collected, and the same trial condition was repeated up to three times.
After two consecutive out-of-range cursor movements, participants repeated the practice procedure for that speed.
If the third repetition also failed the speed criterion, the trial was recorded as invalid and the experiment continued with the next trial.

Questionnaire-only trials followed the main trials for each 4SAM-direction condition.
Each subjective rating followed a cursor movement that satisfied the speed criterion.
If a movement fell outside the permitted speed range, participants repeated only that stimulus, up to three times. If the third repetition also failed, the questionnaire trial was recorded as invalid.
At the end of the experiment, participants could describe any impressions or observations in an open-ended questionnaire.
We refer to these comments as individual observations in the discussion.

\subsection{Measurements}
The primary outcome was a binary response indicating whether the 4SAM stimulus was selected as more resistive than the Flicker control in a main trial, coded as 1 for 4SAM and 0 for Flicker.
For each condition, the 4SAM choice rate was the proportion of valid responses in which participants chose the 4SAM stimulus.
For E2-RQ1, we planned to fit a descending psychometric function relating target operation speed to the probability of choosing Opposite-direction 4SAM over Flicker~\cite{HiraoEtAl2024,HiraoEtAl2023MovePush}.
We defined the speed threshold as the speed at which the fitted choice probability fell to 0.75, halfway between exclusive selection of 4SAM (1.0) and chance (0.5).
This criterion does not mark the disappearance of pseudo-resistance or serve as a test of statistical significance.
We had not specified all parameter constraints, asymptotes, or the level of estimation before data collection.

For each stimulus presentation, we recorded movement duration, total distance traveled, mean and maximum cursor speeds, speed standard deviation, deviation from the target speed, and relative speed error.
Mean cursor speed was calculated by dividing the total distance traveled by the movement duration.
Relative speed error was calculated as the difference between mean and target speed divided by the target speed.
Mean speed and its relative deviation from the target were used to determine movement validity.
The recorded speeds were also used to assess adherence to the target speeds and compare on-screen cursor speeds between the 4SAM stimulus and the Flicker control.

At the trial level, we also recorded stimulus presentation order, cursor movement direction, response time, number of repetitions, reasons for invalidity, and measured cursor speeds for both stimuli.
The choice analysis included main trials whose final attempt satisfied the speed criterion for both stimuli and yielded a valid 2AFC response, regardless of response time.
For participant-level summaries, condition-specific choice rates were calculated from each participant's valid trials and averaged across participants with equal weighting.

\subsection{Results}
\subsubsection{Trial Inclusion and Manipulation Check}
Across all 24 participants, 3,419 of the 3,456 planned main trials (98.9\%) yielded valid 2AFC responses after allowing repetitions.
The remaining 37 trials failed to meet the speed criterion after the maximum number of repetitions.
Across 4,364 attempts, including repetitions, 945 (21.7\%) failed the speed criterion.
At 160~mm/s, 367 of 924 attempts (39.7\%) failed this criterion.
Of the 288 questionnaire-only trials, 287 were valid.

For each valid main trial, we subtracted the mean cursor speed with Flicker from the mean cursor speed with 4SAM and divided the difference by the target speed.
We then averaged these relative differences within each participant.
The mean difference across participants was \(-0.08\%\) of the target speed (unadjusted 95\% CI [\(-0.52\%\), \(0.36\%\)], \(t(23)=-0.37\), two-sided \(p=.715\), \(d_z=-.075\)).

\subsubsection{Threshold Estimation and 4SAM Choice Rate}
\begin{figure*}[!t]
    \centering
    \includegraphics[width=0.88\linewidth,keepaspectratio]{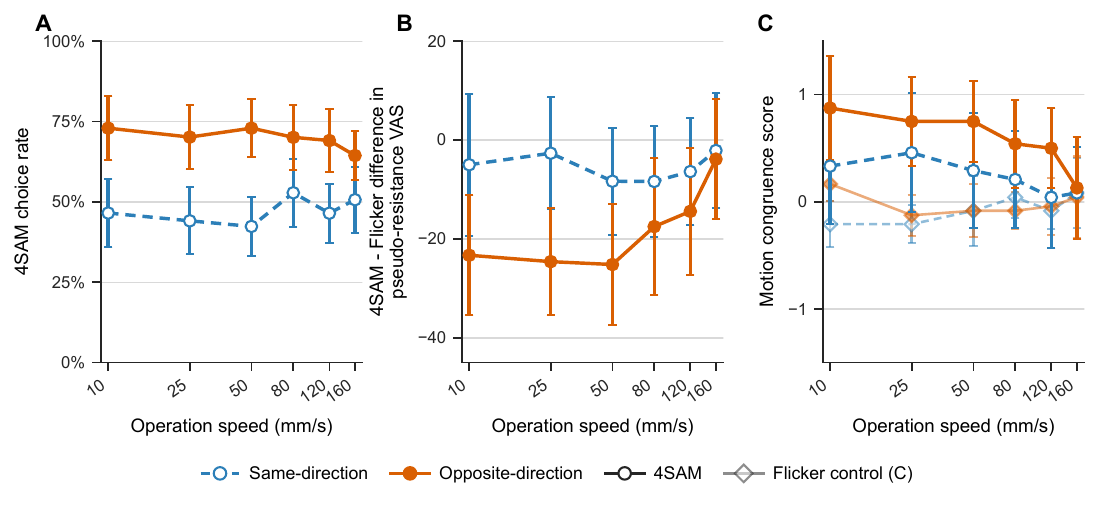}
    \caption{Experiment 2 outcomes across target operation speeds. Error bars show two-sided $t$-based 95\% confidence intervals calculated from participant-level values. (A) 4SAM choice rate. The dashed line denotes chance (0.5). (B) Difference in resistance ratings ($\mathrm{VAS}_{\mathrm{4SAM}}-\mathrm{VAS}_{\mathrm{Flicker}}$). A negative difference indicates stronger perceived resistance for 4SAM because lower ratings represent stronger resistance. (C) Direction-congruence scores for 4SAM and the paired Flicker control. Positive scores indicate reported motion in the intended 4SAM direction and negative scores indicate reported motion against it. The horizontal axis is logarithmically scaled.}
    \label{fig:exp2-speed-outcomes}
\end{figure*}

Fig.~\ref{fig:exp2-speed-outcomes}(A) shows 4SAM choice rates across target operation speeds.
Across the six speeds, participant-mean 4SAM choice rates ranged from 64.4\% to 72.9\% for Opposite-direction 4SAM and from 42.4\% to 52.8\% for Same-direction 4SAM.
Participant means and confidence intervals for all conditions are listed in Table~\ref{tab:choice-tests}.

The mean choice rate for Opposite-direction 4SAM was below the 0.75 criterion at all six speeds.
To avoid extrapolating beyond the observed range of choice rates, we did not fit a psychometric function or estimate a speed threshold.
We therefore used exploratory analyses to compare choice rates with chance and to examine the effects of intended 4SAM direction and operation speed.

First, at each tested speed, we conducted exploratory two-sided one-sample $t$ tests of participant-level 4SAM choice rates against the chance rate of 0.5.
Holm correction was applied separately across the six tests within each 4SAM direction condition.
Opposite-direction rates were significantly above 0.5 at all six speeds ($t(23)=3.95$--$5.23$, all $p_{\mathrm{Holm}}<.002$, $d_z=.81$--$1.07$).
Same-direction rates did not differ significantly from 0.5 at any speed ($t(23)=-1.71$--$0.55$, all $p_{\mathrm{Holm}}>.59$).

Second, to examine how participant-level 4SAM choice rates varied with direction and operation speed, we conducted a $2\times6$ repeated-measures ANOVA. The within-participant factors were Direction (Opposite and Same, based on the intended 4SAM direction) and Speed (target operation speeds of 10, 25, 50, 80, 120, and 160~mm/s).
Greenhouse--Geisser correction was applied to the Speed main effect and the Direction $\times$ Speed interaction.
For each participant, we averaged the six speed-specific choice rates within each direction.
The resulting means were 69.92\% for Opposite-direction 4SAM and 47.16\% for Same-direction 4SAM.
The mean within-participant difference was 22.76 percentage points (unadjusted 95\% CI [11.53, 33.99], based on the $t$ distribution with 23 degrees of freedom).
The Direction main effect was significant ($F(1,23)=17.59$, $p<.001$, $\eta_p^2=.433$).
The Speed main effect was not significant ($F(3.83,88.08)=0.48$, $p=.742$, $\eta_p^2=.020$), and the Direction $\times$ Speed interaction was not significant ($F(3.99,91.73)=2.35$, $p=.060$, $\eta_p^2=.093$).
No follow-up tests were conducted for this ANOVA.

\subsubsection{Resistance VAS}
For each questionnaire-only trial, we calculated the difference in resistance ratings as $\Delta\mathrm{VAS}=\mathrm{VAS}_{\mathrm{4SAM}}-\mathrm{VAS}_{\mathrm{Flicker}}$.
Because the scale ran from 0 (very strong resistance) to 100 (very weak resistance), a negative difference indicated stronger perceived resistance for 4SAM.
Fig.~\ref{fig:exp2-speed-outcomes}(B) includes all available ratings. One questionnaire-only trial was missing for Opposite-direction 4SAM at 160~mm/s, so the repeated-measures analyses used the 23 participants with complete data.

The exploratory VAS analysis used a $2\times6$ repeated-measures ANOVA with Direction and Speed as within-participant factors.
Neither Direction ($F(1,22)=4.25$, $p=.051$, $\eta_p^2=.162$) nor Speed ($F(5,110)=1.82$, $p=.115$, $\eta_p^2=.076$) showed a significant main effect.
The Direction $\times$ Speed interaction was also nonsignificant ($F(5,110)=1.19$, $p=.320$, $\eta_p^2=.051$).

To explore whether $\Delta\mathrm{VAS}$ varied with speed within each 4SAM direction condition, we conducted a separate one-way repeated-measures ANOVA for each direction, with Speed as the within-participant factor.
We applied Holm correction across the two tests.
Speed significantly affected $\Delta\mathrm{VAS}$ for Opposite-direction 4SAM ($F(5,110)=3.43$, $p_{\mathrm{Holm}}=.013$, $\eta_p^2=.135$), but not for Same-direction 4SAM ($F(3.19,70.17)=0.32$, $p_{\mathrm{Holm}}=.819$, $\eta_p^2=.015$, Greenhouse--Geisser corrected).
For Opposite-direction 4SAM, we used two-sided paired \(t\) tests with Holm correction across all 15 speed pairs.
Only the comparison between 10 and 160~mm/s was significant.
Among the 23 participants with complete data, mean \(\Delta\mathrm{VAS}\) increased from \(-23.43\) at 10~mm/s to \(-3.87\) at 160~mm/s, a difference of 19.6 points (unadjusted 95\% CI [9.2, 29.9], \(t(22)=3.92\), \(p_{\mathrm{Holm}}=.011\), \(d_z=.82\)).

\subsubsection{Perceived Motion Direction}
We calculated a direction-congruence score for each rating on the seven-point scale.
When the intended direction of apparent motion in the 4SAM stimulus was rightward, we subtracted the midpoint of 4 from the rating. When it was leftward, we subtracted the rating from 4.
We used the same reference direction for the paired Flicker control.
Scores ranged from $-3$ to $+3$. Positive and negative scores indicated that participants reported motion in or against the intended direction, respectively. Zero indicated no spontaneous motion.
For example, a rating of 3 for intended leftward motion yielded a score of $+1$.

Fig.~\ref{fig:exp2-speed-outcomes}(C) shows condition means and unadjusted two-sided $t$-based 95\% confidence intervals.
For Opposite-direction 4SAM, mean congruence was 0.88 (95\% CI [0.39, 1.36]) at 10~mm/s and 0.13 (95\% CI [$-0.35$, 0.61]) at 160~mm/s.
At 160~mm/s, 7 of 23 participants reported motion in the intended direction, 11 reported no spontaneous motion, and 5 reported motion opposite to the intended direction.
The 95\% CI included zero, so the mean score did not clearly favor either direction.
For Same-direction 4SAM, the corresponding means were 0.33 and 0.08.
Mean scores for Flicker ranged from $-0.21$ to 0.17 across conditions.
No inferential tests were conducted for this outcome.
The Supplemental Material provides the condition-level congruence scores and participant-level 2AFC choice summaries.

\subsection{Discussion}
\subsubsection{Resistance Across Operation Speeds}
Although we could not estimate the speed threshold sought in E2-RQ1, Opposite-direction 4SAM remained a resistance cue throughout the tested range.
Even the highest mean choice rate (72.9\%) fell below the 75\% criterion, yet the rate at 160~mm/s (64.4\%) was still significantly above chance.

The 2AFC task asked which stimulus felt more resistive, whereas the VAS captured the magnitude of perceived resistance for each stimulus.
Even a small difference could favor 4SAM in repeated comparisons.
This may explain why the choice rate remained above chance at 160~mm/s despite the smaller difference in ratings than at 10~mm/s.
The Direction $\times$ Speed interaction was not significant. Repeating the VAS ratings within each condition could help clarify whether the effect of speed differs between directions.

\subsubsection{Asymmetry in Resistance Judgments}
The higher overall choice rate for Opposite-direction 4SAM than for Same-direction 4SAM suggests that the intended direction of apparent motion relative to cursor movement contributed to perceived resistance (E2-RQ2).
Both 4SAM direction conditions used the same edge widths and luminance cycle, and the Flicker control reproduced the luminance cycle of the central region in both conditions.
The common luminance cycle alone is therefore unlikely to explain the difference between directions.
Same-direction choice rates did not differ significantly from chance at any speed, so reversing the cue did not produce clear evidence of reduced resistance.

Reducing C-D gain can make an object feel heavier, whereas increasing it can make the object feel lighter~\cite{SamadEtAl2019Weight,RicciEtAl2025}.
The models fitted in these studies predict that equal increases and decreases in gain from 1.0 can produce unequal changes in perceived weight.
Our choice rates suggest a related asymmetry in resistance judgments when the intended direction of apparent motion is reversed.

With a gain above 1.0, users can move the entire object a given distance on screen with a smaller hand movement.
In our task, reversing the intended direction of apparent motion left the C-D gain at 1.0.
Opposite-direction 4SAM may have suggested that the cursor resisted the user's action, whereas Same-direction 4SAM may simply have reinforced the expected direction of movement without suggesting that less effort was needed.
We did not assess assistance directly. Future studies should ask participants to rate assistance and resistance separately to determine whether Same-direction 4SAM can make dragging feel easier.

\subsubsection{Perceived Motion and Resistance at High Speed}
At 2~Hz, the target movement times for the 100-mm drag corresponded to 20 complete 4SAM cycles at 10~mm/s but only 1.25 cycles at 160~mm/s.
Fewer repetitions may have made it harder to discern the direction of motion within the cursor.
At 160~mm/s, 39.7\% of attempts failed the speed criterion, so the choice rates describe only those attempts in which participants could maintain the required pace.
Even on successful attempts, pacing may have drawn attention away from the stimulus.
In the open-ended questionnaire, one participant described having little attention left for visual information at high speeds, although another found the resistance difference easier to judge at higher speeds.

At 160~mm/s, the mean direction-congruence score for Opposite-direction 4SAM was close to zero even though the group still chose 4SAM more often than Flicker.
A weak motion cue might influence resistance judgments without participants being able to report its direction reliably.
The repeated 2AFC task may also have been more sensitive. Participants made up to 12 comparisons per condition but reported motion direction only once, on a separate trial.
These data cannot establish whether the cue acted outside conscious awareness. Collecting both judgments on the same trials would allow us to test whether participants still favor Opposite-direction 4SAM when they report no internal motion.

\section{General Discussion}
\subsection{Findings and Implications for Pseudo-Haptic Design}
Across two experiments, the 4SAM stimulus consistently served as a resistance cue at a C-D gain of 1.0 when the intended apparent motion opposed cursor movement.
In Experiment 1, the mean PSEs corresponded to C-D gains of 0.801--0.865 for the plain cursor across 1, 2, and 3~Hz.
In Experiment 2, participants chose Opposite-direction 4SAM as more resistive than Flicker at rates above chance at all six target speeds (10--160~mm/s).
These findings suggest using Opposite-direction 4SAM to convey resistance in this task, although neither experiment established how to set its intensity.
To calibrate the intensity of this cue across operation speeds, future studies could repeat the C-D gain matching task from Experiment 1 at each of the six speeds.

Whereas conventional C-D gain manipulation changes the displayed displacement of the entire object, our method maintains a C-D gain of 1.0 while presenting 4SAM through internal luminance changes.
Unlike methods based on background motion, the proposed method localizes the motion cue within the manipulated object.
Accordingly, the method provides an example of a pseudo-haptic design that separates object-position control from the visual motion cue used to convey resistance.

Although changing cursor displacement can be beneficial in some tasks~\cite{VanMensvoortEtAl2008Usability}, preserving the mapping lets designers introduce a resistance cue even when two objects must remain aligned during manipulation.
Section~\ref{sec:applications} illustrates this constraint in lifting and sliding tasks.

\subsection{Possible Mechanisms and Alternative Explanations}
Previous studies of Pseudo-Haptics have implicated both visuomotor prediction errors and speed cues~\cite{TakamukuGomi2015,SuzuishiEtAl2026}.
If opposing motion made the cursor appear slower, participants might have moved faster to compensate.
We detected no significant differences in mean cursor speed across 4SAM repetition rates in Experiment 1 or between 4SAM and Flicker overall in Experiment 2.
However, Experiment 1 compared only 4SAM presentations, and Experiment 2 restricted the analysis to movements within $\pm20\%$ of the target speed.
These comparisons cannot establish whether the cursor appeared to move at the same speed.
In the open-ended questionnaire, one participant described a change in apparent speed when switching between stimuli but did not specify which appeared slower.

The perceived direction of motion within the cursor might itself signal opposition to the user's action even if the cursor appears to move at the expected speed.
Alternatively, internal motion could change how the cursor's movement as a whole is perceived.
In the study by Yokosaka et al.~\cite{YokosakaEtAl2023ForceIllusion}, a perceived trajectory bend helped account for the sensation of unintended force.
Asking participants to match the apparent speed and trajectory of the cursor independently of their resistance judgments could help distinguish these accounts.

\section{Applications}\label{sec:applications}
\begin{figure*}[!t]
    \centering
    \setlength{\unitlength}{\dimexpr\linewidth/510\relax}
    \newcommand{\demolink}[3]{\put(#1,#2){\href{https://mori-eish.github.io/rp-web-demo/\#demo/#3}{\makebox(166,94){}}}}
    \begin{picture}(510,211)
        \put(0,0){\includegraphics[width=\linewidth]{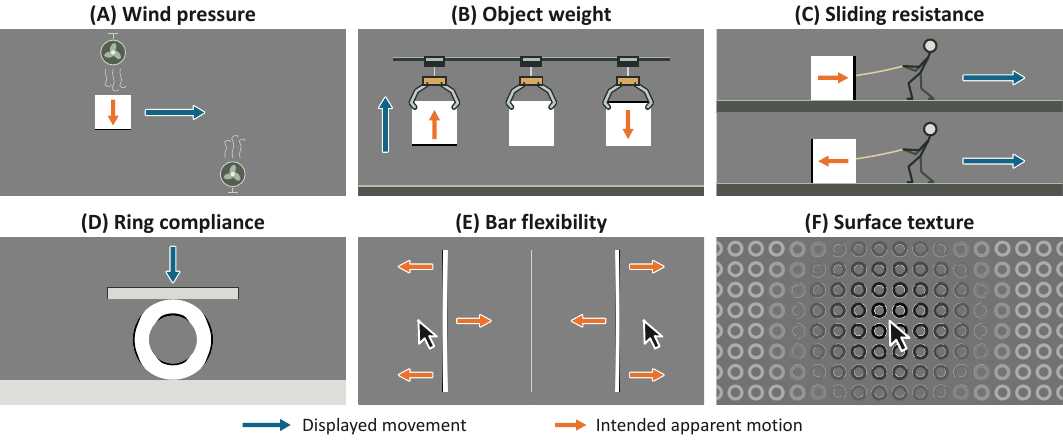}}
        \demolink{0}{117}{fan-wind}
        \demolink{172}{117}{lifting-weight}
        \demolink{344}{117}{pulling-square}
        \demolink{0}{17}{donut-compliance}
        \demolink{172}{17}{bending-bar}
        \demolink{344}{17}{donut-tiles}
    \end{picture}
    \caption{Intended pseudo-haptic effects of 4SAM. Blue arrows show object motion and orange arrows show intended apparent motion. Panel (E) shows two pointer positions and (F) a portion of the ring array. Each panel links to its demonstration at \url{https://mori-eish.github.io/rp-web-demo/}.}
    \label{fig:applications}
\end{figure*}

We developed six web demonstrations to explore how 4SAM might convey the response of an object to a force while preserving its trajectory or shape (Fig.~\ref{fig:applications}).
Because the stimulus changes luminance within the object, designers can vary the cue even when the object must stay aligned with a gripper or remain in contact with another surface.
Readers can try all six demonstrations at \url{https://mori-eish.github.io/rp-web-demo/}.

\subsection{Force and Resistance During Motion}
In \emph{Wind pressure} [Fig.~\ref{fig:applications}(A)], we orient the 4SAM stimulus vertically to suggest that a crosswind pushes the cursor in the direction of each fan's airflow.
The cue can switch from downward to upward without deflecting the cursor from its horizontal path.

In \emph{Object weight} [Fig.~\ref{fig:applications}(B)], we use 4SAM to suggest a heavier load by directing the apparent motion downward as the rightmost square rises.
For comparison, the left square uses 4SAM with intended upward apparent motion and the center square flickers uniformly.
All three squares can rise at the same speed and remain aligned with their grippers, so the cue to weight does not depend on a delay in the lift.

In \emph{Sliding resistance} [Fig.~\ref{fig:applications}(C)], we aim to make the lower square appear harder to pull than the upper square.
The intended apparent motion opposes the pull in the lower square and follows it in the upper square.
4SAM allows us to vary this friction cue while keeping the two squares vertically aligned and their speeds identical throughout the pull.

\subsection{Compliance and Surface Texture}
In \emph{Ring compliance} [Fig.~\ref{fig:applications}(D)], we aim to convey the sensation of a ring yielding under pressure from a plate.
Once the plate stops at contact, further downward input widens the ring's luminance-modulated edge regions.
The repeating luminance sequence can sustain the cue to compression even when both objects are stationary, with no change in the contact point or the ring's shape.

In \emph{Bar flexibility} [Fig.~\ref{fig:applications}(E)], we use local differences in apparent motion to suggest that the bar bends under pressure.
Segments near the pointer signal motion away from it, while more distant segments signal motion in the opposite direction.
The apparent bend can thus follow the pointer along the bar even though its outline remains straight.

In \emph{Surface texture} [Fig.~\ref{fig:applications}(F)], we use an array of rings to evoke the feel of a surface that yields locally beneath the pointer.
To suggest a local response to touch, we reverse the intended apparent motion on the half of each nearby ring facing the pointer.
The cue can move across the surface while the spacing and shape of the rings remain unchanged.

These sensations are design goals. Our experiments assessed perceived resistance during active horizontal dragging.

\section{Limitations and Future Work}
Both experiments used horizontal mouse movements on a 2D desktop display, and most participants were young adults recruited at a university.
Studies with a broader range of participants could examine how the cue depends on viewing distance, stimulus size, input device, and movement direction in desktop, virtual reality, and augmented reality settings.

In Experiment 2, the difference in choice rates between Opposite- and Same-direction 4SAM varied across participants (see the Supplemental Material).
Ban and Ujitoko~\cite{BanUjitoko2024} found that frequent mouse users reported greater heaviness at low C-D gain and greater lightness at high C-D gain than infrequent users.
They observed a similar pattern in participants who localized the pointer more accurately using vision or proprioception.
Future studies should test whether mouse use and localization accuracy also predict how strongly the intended 4SAM direction influences resistance judgments when the cursor follows the baseline position mapping.
An independent test of how accurately participants distinguish leftward from rightward apparent motion within a moving cursor could reveal whether this ability explains additional variation in their choice rates.

We varied the 4SAM repetition rate and operation speed in separate experiments. In Experiment 2, faster movements over the fixed distance also shortened exposure to the stimulus.
Varying distance, speed, and repetition rate together would allow comparisons at matched exposure durations or numbers of cycles.
Both experiments tested the complete 4SAM sequence, so they do not isolate the contributions of forward phi and reversed phi to perceived resistance.
Measuring the apparent speed and directional clarity of the internal motion alongside perceived resistance could reveal which stimulus parameters allow reliable control of resistance intensity.

A C-D gain PSE expresses a match in perceived resistance. It does not quantify physical force or muscular effort.
We measured cursor speed to check pacing, leaving open how the cue affects performance when users choose their own pace.
Future studies could compare 4SAM with C-D gain manipulation, shape deformation, and background motion at matched levels of perceived resistance.
Endpoint accuracy, completion time, perceived naturalness, and usability would help assess the value of preserving the baseline position mapping.
Longer sessions could also reveal how comfort and perceived resistance change with repeated use.

The demonstrations in Section~\ref{sec:applications} provide examples for testing whether 4SAM can reliably convey weight, compliance, and texture.
Comparing active manipulation with passive viewing could help identify which impressions depend on the user's own movement.

\section{Conclusion}
We proposed a Pseudo-Haptics method that uses a 4SAM stimulus inside the cursor to convey resistance during dragging without introducing a positional mismatch relative to the baseline input--position mapping.
In Experiment 1, mean PSEs did not decrease monotonically with increasing 4SAM repetition rate. The mean C-D gain required for a plain cursor to match the perceived resistance of the 4SAM cursor ranged from 0.801 to 0.865 and was significantly below 1.0 at each repetition rate (1, 2, and 3~Hz).

In Experiment 2, mean 4SAM choice rates ranged from 64.4\% to 72.9\% for Opposite-direction 4SAM and from 42.4\% to 52.8\% for Same-direction 4SAM, a mean difference of 22.8 percentage points across speeds.
At all six speeds (10--160~mm/s), Opposite-direction rates significantly exceeded chance but fell below the 75\% criterion for estimating a speed threshold.
For Opposite-direction 4SAM, the difference in resistance ratings between 4SAM and Flicker was smaller at 160~mm/s than at 10~mm/s.
Future studies should vary operation speed and exposure duration independently to test whether shorter viewing times account for this smaller difference.

Together, these findings support the use of Opposite-direction 4SAM as a visual resistance cue during horizontal dragging in the tested desktop task.
We also developed six interactive web demonstrations illustrating how the same principle could suggest forces, compliance, and surface texture while preserving object trajectories or shapes.

\appendix[Experiment 2 Choice Rates by Condition]
\begin{table}[!ht]
\caption{Participant-Mean 4SAM Choice Rates and Tests Against 50\% (\(n=24\))}
\label{tab:choice-tests}
\centering
\begin{tabular}{@{}llrrrr@{}}
\toprule
Direction & mm/s & Mean [95\% CI] (\%) & \(t(23)\) & \(p_{\mathrm{Holm}}\) & \(d_z\)\\
\midrule
Opposite & 10 & 72.9 [63.0, 82.9] & 4.76 & \(<.001\) & 0.97 \\
Opposite & 25 & 70.1 [60.1, 80.1] & 4.17 & .0015 & 0.85 \\
Opposite & 50 & 72.9 [63.9, 82.0] & 5.23 & \(<.001\) & 1.07 \\
Opposite & 80 & 70.1 [60.0, 80.2] & 4.12 & .0015 & 0.84 \\
Opposite & 120 & 69.1 [59.4, 78.8] & 4.07 & .0015 & 0.83 \\
Opposite & 160 & 64.4 [56.9, 71.9] & 3.95 & .0015 & 0.81 \\
Same & 10 & 46.5 [35.9, 57.2] & -0.68 & 1.0000 & -0.14 \\
Same & 25 & 44.1 [33.7, 54.5] & -1.17 & 1.0000 & -0.24 \\
Same & 50 & 42.4 [33.1, 51.6] & -1.71 & .5995 & -0.35 \\
Same & 80 & 52.8 [42.2, 63.4] & 0.55 & 1.0000 & 0.11 \\
Same & 120 & 46.5 [37.3, 55.7] & -0.79 & 1.0000 & -0.16 \\
Same & 160 & 50.7 [40.4, 60.9] & 0.14 & 1.0000 & 0.03 \\
\bottomrule
\end{tabular}\par
\smallskip
\raggedright
Direction refers to the intended apparent motion relative to cursor movement. The intervals are unadjusted. Two-sided one-sample \(t\) tests used all 24 participants, and Holm correction was applied across the six speeds within each direction. Cohen's \(d_z\) is the difference from 0.5 divided by the between-participant standard deviation.
\end{table}

\end{document}

\title{Supplemental Material\\ Pseudo-Haptics Without Positional Mismatch: Resistance through Four-Stroke Apparent Motion}
\author{Eishin~Morishita\textsuperscript{*}, Yutaro~Hirao\textsuperscript{*}, Hiroki Ota,\\
Monica Perusquia-Hernandez, Hideaki Uchiyama, and Kiyoshi Kiyokawa%
\thanks{\textit{\textsuperscript{*}\,Eishin Morishita and Yutaro Hirao contributed equally to this work and share first authorship.}\protect\\
\textit{(Corresponding authors: Eishin Morishita; Yutaro Hirao.)}}%
\IEEEcompsocitemizethanks{\IEEEcompsocthanksitem Yutaro Hirao is with the Faculty of Library, Information and Media Science, University of Tsukuba, Tsukuba, Ibaraki 305-8550, Japan. The other authors are with the Nara Institute of Science and Technology, Ikoma, Nara 630-0192, Japan.\protect\\
E-mail: morishita.eishin.mk7@naist.ac.jp; yutarohirao@gmail.com;\protect\\
tesula22@gmail.com; m.perusquia@is.naist.jp;\protect\\
hideaki.uchiyama@is.naist.jp; kiyo@is.naist.jp.}}

\maketitle

\IEEEraisesectionheading{\section{Scope and Relation to the Main Paper}}
Sections~\ref{sec:methods} and~\ref{sec:exp1-results} document the preprocessing and screen-distance calibration of the Experiment 1 cursor trajectories and provide additional methodological and descriptive details. The remaining sections report condition-level direction-congruence scores and participant-level choice rates for Experiment 2. The main paper uses four-stroke apparent motion (4SAM), which combines forward phi and reversed phi transitions to sustain apparent motion in one direction.

The participant-level summaries are exploratory and descriptive. For Experiment 1, we report the overall test of the effect of 4SAM repetition rate and reproduce the pairwise comparisons from the main paper. All confidence intervals are unadjusted two-sided 95\% intervals.

\section{Additional Methodological Details}\label{sec:methods}
\subsection{Additional Stimulus Details}\label{sec:implementation-details}
The 4SAM stimulus modulates the luminance of three regions within a 17-mm square cursor. The central region is flanked by two lateral edge regions, each 0.68~mm wide. Region boundaries remain fixed in cursor-local coordinates. Edge width was selected by informally comparing candidate widths during cursor movement; it is an empirical implementation choice, not an estimate of an optimal width. Spatial dimensions, contrast, and transition waveform were not independently manipulated.

In the four-state sequence shown in the stimulus-design figure in the main paper, $S_0\rightarrow S_1$ and $S_2\rightarrow S_3$ preserve contrast polarity (forward phi). $S_1\rightarrow S_2$ and the cycle-boundary transition $S_3\rightarrow S_0$ reverse contrast polarity (reversed phi). The sequence is designed to align the apparent-motion signals across transitions. The sequence repetition rate is the number of complete four-state cycles per second. Adjacent states are linearly interpolated in the shader. Cursor translation and internal luminance modulation are implemented separately; the pattern does not impart physical displacement to the cursor regions.

\subsection{Experiment 1 Staircase Details}
For each of the three 4SAM repetition rates, two interleaved staircases started at C-D gains of 0.2 and 1.8. A response indicating greater Test resistance increased the next C-D gain; the opposite response decreased it. An update beyond the range was clamped to 0.2 or 1.8, and the staircase continued. The initial step was 0.4, halved after every two response reversals. Each series ended at six reversals, with a safety cap of 50 trials across the two series in a block.

All 28 participants and all 168 series were retained. There were 2,083 responses, no missing logs required for PSE estimation, and no block reached the cap. Clamping kept the gain at 0.2 on two trials and at 1.8 on 12 trials. In all 11 affected staircases, the adjustment direction subsequently reversed and the gain was updated away from the bound. Since every series reached six reversals, each participant's PSE at each repetition rate was the mean of four reversal values: the last two from each series. Boundary-clamped trials were not used as an exclusion criterion.

\subsection{Experiment 1 Cursor-Trajectory Preprocessing and Screen Calibration}\label{sec:trajectory}
We matched each main-trial trajectory to the trial log by participant and trial index. Stimulus order identified the phase containing the 4SAM reference at a C-D gain of 1.0. Within that phase, we sorted samples by their logged timestamps and retained the last sample at each duplicate timestamp. We then retained the final contiguous run of active cursor samples. The all-zero position marked periods when the cursor was hidden. In trials in which the 4SAM reference was presented second, the phase flag could change before the previous cursor was hidden. The retained run began after this gap, which removed 204 samples belonging to the previous stimulus. This procedure retained one reference trajectory for each of the 2,083 main trials from all 28 participants.

The orthographic camera centered the horizontal movement bounds about \(x=0\). The cursor began one display pixel inside the left bound. For each participant, we used the modal logged initial \(x\)-position as \(x_{\mathrm{start}}\) and reflected the left bound about zero to reconstruct the right goal, \(x_{\mathrm{goal}}\). The left bound was recovered from the minimum logged \(x\)-position across reference trajectories. The most rightward recorded positions corroborated the reconstructed goal. We converted Unity world units into screen millimeters by multiplying by \(100/(x_{\mathrm{goal}}-x_{\mathrm{start}})\), using the nominal 100-mm start-to-goal distance. The resulting factors ranged from 49.89 to 52.55~mm per world unit.

For path speed, we summed the planar Euclidean distance between consecutive retained positions. For net horizontal speed, we subtracted the first \(x\)-position from the last. We converted each distance to millimeters and divided by the elapsed time between the first and last retained samples. The analysis first averaged trial-level speeds within each participant and repetition rate. The paired comparisons across repetition rates used path speed, and the descriptive comparison with the 25~mm/s target used net horizontal speed.

\subsection{Experiment 2 Questionnaire and Speed-Control Details}
\subsubsection{Questionnaire Trials}
Questionnaire-only trials followed completion of the ordinary trials for each 4SAM direction condition. In Same-direction 4SAM, the intended apparent motion matched cursor movement. In Opposite-direction 4SAM, it opposed cursor movement. Each stimulus was rated immediately after its movement and speed check. If a stimulus movement failed the speed criterion, that stimulus was repeated before its rating. These trials did not contribute a 2AFC response. A break followed each speed block, and the next block began when the participant was ready.

\subsubsection{Speed, Exposure, and Interpretation}
Operation speed was varied over a fixed 100-mm distance while the 4SAM repetition rate remained at 2~Hz. Speed therefore covaried with movement duration and the number of cycles available during movement. The nominal durations ranged from 10~s at 10~mm/s to 0.625~s at 160~mm/s. This design does not independently distinguish speed from exposure duration or cycle count.

Maintaining the speed criterion was more difficult at high speeds. Consequently, the high-speed rating results may reflect both changes in available visual motion information and changes in the attention required for speed control. These are alternative explanations, not mechanisms established by the experiment. Similarly, the absence of a static baseline limits conclusions about the absolute contribution of Flicker itself. The 4SAM--Flicker VAS differences quantify relative resistance. They cannot establish the absolute magnitude of resistance elicited by the 4SAM stimulus alone.

\section{Experiment 1 Additional Results}\label{sec:exp1-results}
\subsection{4SAM Repetition Rate and PSE}
A one-way repeated-measures ANOVA with sequence repetition rate as the within-participant factor did not detect an overall effect on PSE across the 28 participants, \(F(2,54)=2.24\), \(p=.116\), \(\eta_p^2=.077\).
The sample-size calculation targeted this overall effect and did not assess power for the \(t\) tests.

The original analysis plan specified two-sided tests as the default.
After inspecting the data, we chose one-sample \(t\) tests to compare PSEs with a C-D gain of 1.0 and paired \(t\) tests to compare PSEs across repetition rates.
We therefore report both sets of PSE comparisons as exploratory.

Table~\ref{tab:pse-pairs} reproduces the mean paired differences and confidence intervals reported in the main paper. All comparisons use the same 28 participants, with no participant or series exclusions. The tests are two-sided paired $t$ tests with Holm correction across the three pairs of repetition rates; $d_z$ uses the standard deviation of participant-level paired differences. These are the existing Experiment 1 comparisons, not additional tests.

\begin{table}[h]
\centering\small
\caption{Mean PSE differences (PSE at the lower repetition rate minus PSE at the higher rate), unadjusted 95\% CI, Holm-adjusted $p$, and paired $d_z$; $n=28$.}
\label{tab:pse-pairs}
\begin{tabular}{rcrr}\toprule
Pair (Hz) & Difference [95\% CI] & $p_H$ & $d_z$ \\\midrule
1--2 & 0.064 [0.0001, 0.1284] & .149 & .388 \\
1--3 & 0.045 [$-0.015$, 0.105] & .278 & .288 \\
2--3 & $-0.020$ [$-0.087$, 0.047] & .553 & $-.114$ \\\bottomrule
\end{tabular}
\end{table}
The paired test statistics are $t(27)=2.06$, $1.52$, and $-0.60$, respectively. The confidence intervals are unadjusted, whereas the reported $p$ values control the three-comparison family. None of these comparisons supports a difference in PSE between repetition rates after correction.

\subsection{Net Horizontal Speed}
For comparison with the target speed of 25~mm/s, mean net horizontal speeds for the 4SAM reference across all 28 participants were 26.21, 27.87, and 26.98~mm/s at 1, 2, and 3~Hz, respectively.
The pairwise tests reported in the main paper used path speed.

\subsection{Post-Experiment Direction and Response Speed}
After the three blocks, participants viewed the 2-Hz 4SAM stimulus once for 5~s in a stationary cursor. The intended apparent motion was leftward. Participants then moved a response cursor from the screen center to report the perceived motion direction and speed. Recording ended when the cursor reached a circular boundary or after a 5-s time limit. Participants who perceived no motion could finish without moving.

\begin{figure}[!htb]
\centering
\includegraphics[width=.88\linewidth]{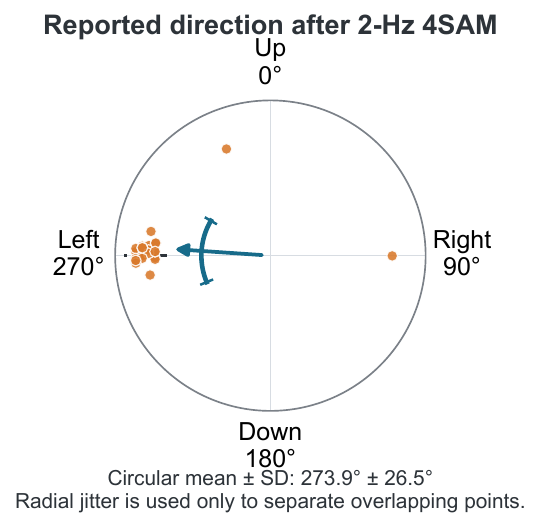}
\caption{Directions reported after viewing the 2-Hz 4SAM stimulus ($n=26$ participants who moved the response cursor). Orange points represent participant-level directions; radial jitter only separates overlapping observations and does not encode response speed. The blue arrow and arc show the circular mean and one circular standard deviation, respectively. The dashed black segment marks the intended leftward direction ($270^\circ$).}
\label{fig:exp1-direction}
\end{figure}

Two of 28 participants did not move the response cursor. For the remaining 26, with screen-up defined as $0^\circ$ and angles increasing clockwise, the circular mean was $273.9^\circ$ and circular standard deviation was $26.5^\circ$. The intended leftward direction was $270^\circ$. Figure~\ref{fig:exp1-direction} shows the participant-level directions. All 28 participants contributed to the primary PSE analysis. The 26 participants with a response direction contributed to the directional summary and the exploratory PSE sensitivity analysis.

Among the 26 moving respondents, mean response-cursor speed was 2.72~mm/s (SD 2.42; median 1.78). Ten reached the boundary and 16 ended at the time limit. These values describe the reporting movement. The mapping between perceived speed and response-cursor speed was not calibrated, so time-limit termination cannot establish very slow perceived motion. This measure was collected only at 2~Hz and cannot support a comparison of perceived speeds across repetition rates. No inferential test or inferential effect size is reported for this descriptive manipulation check.

\section{Experiment 2 \texorpdfstring{\\}{}Data Inclusion and Scoring}
\subsection{Available Observations}
The 2AFC summaries include 3,419 valid final responses from all 24 participants. A main trial contributed when both cursor movements on the final attempt met the \(\pm20\%\) speed criterion and the participant gave a valid 2AFC response, regardless of response time. The other 37 planned trials exhausted the allowed repetitions without satisfying the speed criterion. Each speed-by-direction condition contributed up to 12 responses per participant, at target speeds of 10, 25, 50, 80, 120, and 160~mm/s.

Across speeds, the 4SAM stimulus was judged more resistive than Flicker in 1,199 of 1,717 Opposite-direction trials (69.8\%) and 800 of 1,702 Same-direction trials (47.0\%). These percentages pool trials within each direction. The main paper's comparisons against chance and repeated-measures ANOVA use participant-level choice rates within each speed-by-direction condition.

The questionnaire summaries use 287 valid 4SAM--Flicker pairs from the same 24 participants. Participant 04 lacked the 160-mm/s Opposite-direction questionnaire pair. All available observations are retained for the descriptive summaries, without imputation or outcome-based exclusion. Thus, that condition has $n=23$ and the other conditions have $n=24$. This differs from the main paper's repeated-measures VAS analyses, which used 23 complete cases across all conditions.

\subsection{Direction Transformations}
The seven-point rating $r$ ranged from 1 (leftward) through 4 (no spontaneous motion) to 7 (rightward). The centered screen-coordinate score is $c=r-4$. Let $m=+1$ for rightward operation and $m=-1$ for leftward operation. The operation-relative score is $u=mc$: positive values denote motion in the operation direction.

Let $d=+1$ for Same-direction 4SAM and $d=-1$ for Opposite-direction 4SAM. The direction-congruence score is $q=dmc$, ranging from $-3$ to $+3$. Positive values indicate that the reported direction matches the intended direction of apparent motion in the 4SAM stimulus. The same $d$ and $m$ are applied to the paired Flicker rating, even though Flicker has no intended motion direction. The paired difference is $\Delta q=q_{\mathrm{4SAM}}-q_{\mathrm{Flicker}}$.

\subsection{Aggregation and Uncertainty}
For each speed-by-direction cell, Table~\ref{tab:direction} reports means of participant-level scores. The confidence interval for a mean is $\bar{x}\pm t_{.975,n-1}s/\sqrt{n}$. For $\Delta q$, $s$ is the sample standard deviation of paired participant-level differences. Each participant contributes one questionnaire pair per available cell; these are not repeated estimates of that participant's reliability.

Table~\ref{tab:participants} pools valid 2AFC responses across speeds within each participant and 4SAM direction condition. Each pooled percentage is the number of 4SAM selections divided by the number of valid responses. Direction-congruence means in that table average the available speed conditions equally. They are descriptive summaries, not substitutes for the condition-level repeated-measures analysis.

\section{Experiment 2 \texorpdfstring{\\}{}Perceived Motion Direction}
Table~\ref{tab:direction} extends the motion-congruence panel of the main paper's Experiment 2 results figure by reporting both 4SAM and paired Flicker scores and their paired difference. At 10~mm/s, mean 4SAM congruence was positive in both direction conditions; at 160~mm/s, the means were closer to zero. These endpoint comparisons are descriptive and do not establish a monotonic speed effect.

A score near zero can arise from a midpoint response or from averaging different directional responses. It does not show that visual motion was absent, that a cue was processed unconsciously, or that the resistance effect disappeared. Because the rating task sampled each condition only once per participant, the relation between explicit direction reports and repeated resistance judgments remains to be tested directly.

\begin{table*}[t]
\centering\small
\caption{Experiment 2 direction-congruence scores, mean [95\% CI]. O = Opposite-direction; S = Same-direction. Scores are aligned with the intended 4SAM direction. $\Delta q$ is the paired difference (4SAM minus Flicker). All available questionnaire pairs are included. CIs are descriptive and unadjusted.}
\label{tab:direction}
\begin{tabular}{lrrccc}
\toprule
Direction & Speed (mm/s) & $n$ & 4SAM & Flicker & $\Delta q$ \\
\midrule
O & 10 & 24 & 0.88 [0.39, 1.36] & 0.17 [0.01, 0.33] & 0.71 [0.23, 1.18] \\
O & 25 & 24 & 0.75 [0.33, 1.17] & -0.12 [-0.31, 0.06] & 0.88 [0.46, 1.29] \\
O & 50 & 24 & 0.75 [0.37, 1.13] & -0.08 [-0.33, 0.16] & 0.83 [0.43, 1.24] \\
O & 80 & 24 & 0.54 [0.13, 0.95] & -0.08 [-0.26, 0.09] & 0.62 [0.20, 1.05] \\
O & 120 & 24 & 0.50 [0.13, 0.87] & -0.04 [-0.31, 0.22] & 0.54 [0.09, 0.99] \\
O & 160 & 23 & 0.13 [-0.35, 0.61] & 0.04 [-0.34, 0.42] & 0.09 [-0.61, 0.79] \\
S & 10 & 24 & 0.33 [-0.20, 0.87] & -0.21 [-0.42, 0.01] & 0.54 [-0.07, 1.15] \\
S & 25 & 24 & 0.46 [-0.10, 1.01] & -0.21 [-0.38, -0.03] & 0.67 [0.10, 1.23] \\
S & 50 & 24 & 0.29 [-0.24, 0.83] & -0.08 [-0.41, 0.24] & 0.38 [-0.18, 0.93] \\
S & 80 & 24 & 0.21 [-0.24, 0.66] & 0.04 [-0.15, 0.24] & 0.17 [-0.36, 0.69] \\
S & 120 & 24 & 0.04 [-0.43, 0.52] & -0.08 [-0.26, 0.09] & 0.12 [-0.41, 0.66] \\
S & 160 & 24 & 0.08 [-0.35, 0.51] & 0.08 [-0.24, 0.41] & 0.00 [-0.53, 0.53] \\
\bottomrule
\end{tabular}
\end{table*}

\begin{table*}[t]
\centering\small
\caption{All 24 participants in Experiment 2. Choice columns show pooled 4SAM selections/valid responses (\%) across speeds. Congruence columns are mean 4SAM direction-congruence scores across available speeds. O = Opposite-direction; S = Same-direction. $N_q$ is the number of available questionnaire pairs (O, S).}
\label{tab:participants}
\begin{tabular}{rccrrc}
\toprule
Participant & Choice O & Choice S & Congruence O & Congruence S & $N_q$ (O, S) \\
\midrule
01 & 37/72 (51.4) & 34/72 (47.2) & 1.00 & 0.17 & 6, 6 \\
02 & 47/72 (65.3) & 42/72 (58.3) & 1.33 & 0.17 & 6, 6 \\
03 & 70/72 (97.2) & 48/71 (67.6) & 2.00 & 0.83 & 6, 6 \\
04 & 65/71 (91.5) & 5/72 (6.9) & 0.20 & 1.33 & 5, 6 \\
05 & 65/70 (92.9) & 11/67 (16.4) & 2.00 & 1.17 & 6, 6 \\
06 & 61/72 (84.7) & 22/72 (30.6) & 1.17 & -0.83 & 6, 6 \\
07 & 67/72 (93.1) & 66/72 (91.7) & 0.50 & -0.83 & 6, 6 \\
08 & 46/72 (63.9) & 36/72 (50.0) & 0.17 & -0.17 & 6, 6 \\
09 & 44/72 (61.1) & 33/72 (45.8) & 0.17 & -0.67 & 6, 6 \\
10 & 36/72 (50.0) & 33/71 (46.5) & 0.83 & 1.50 & 6, 6 \\
11 & 59/71 (83.1) & 40/69 (58.0) & 0.83 & 0.33 & 6, 6 \\
12 & 63/70 (90.0) & 36/70 (51.4) & 0.17 & -0.17 & 6, 6 \\
13 & 30/72 (41.7) & 30/72 (41.7) & -0.33 & 0.50 & 6, 6 \\
14 & 43/72 (59.7) & 28/70 (40.0) & 0.67 & 0.50 & 6, 6 \\
15 & 42/72 (58.3) & 30/72 (41.7) & 1.00 & 0.17 & 6, 6 \\
16 & 36/72 (50.0) & 40/69 (58.0) & 0.50 & -0.33 & 6, 6 \\
17 & 34/70 (48.6) & 39/71 (54.9) & -0.17 & 0.00 & 6, 6 \\
18 & 58/69 (84.1) & 36/64 (56.2) & 1.33 & 1.83 & 6, 6 \\
19 & 34/72 (47.2) & 37/72 (51.4) & 0.33 & -0.67 & 6, 6 \\
20 & 62/72 (86.1) & 34/72 (47.2) & 0.17 & 0.17 & 6, 6 \\
21 & 34/72 (47.2) & 27/72 (37.5) & 0.00 & 0.00 & 6, 6 \\
22 & 67/72 (93.1) & 10/72 (13.9) & 0.33 & 0.50 & 6, 6 \\
23 & 54/72 (75.0) & 46/72 (63.9) & 0.33 & -0.17 & 6, 6 \\
24 & 45/72 (62.5) & 37/72 (51.4) & -0.33 & 0.33 & 6, 6 \\
\bottomrule
\end{tabular}
\end{table*}

\section{Experiment 2 Participant-Level \texorpdfstring{\\}{}Resistance Judgments}
\begin{figure*}[t]
\centering
\includegraphics[width=.98\textwidth]{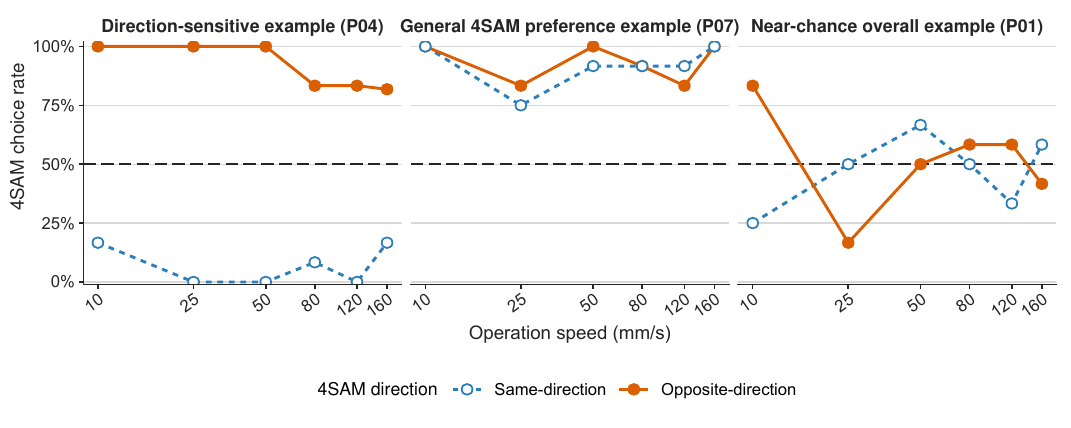}
\caption{Illustrative participant-level 4SAM choice rates across operation speeds: Participant 04 (left), Participant 07 (center), and Participant 01 (right). Points show condition-specific proportions based on up to 12 valid responses; the dashed horizontal line indicates 0.5. The examples were selected post hoc to illustrate observed heterogeneity, not statistically identified participant groups. For Participant 01, ``near-chance overall'' describes the pooled rates across speeds, not each speed condition.}
\label{fig:exp2-individual-patterns}
\end{figure*}

The full participant summary in Table~\ref{tab:participants} makes the variability behind the aggregate choice rates explicit. Figure~\ref{fig:exp2-individual-patterns} illustrates three observed patterns: a large directional difference (Participant 04), high 4SAM choice rates in both directions (Participant 07), and pooled rates near 0.5 in both directions (Participant 01). These examples were selected after inspecting the data for illustration; they are not a random sample, a clustering result, or evidence of discrete perceptual types.

For Participant 04, pooled Same- and Opposite-direction 4SAM choice rates were 6.9\% and 91.5\%, respectively. For Participant 07 they were 91.7\% and 93.1\%; for Participant 01 they were 47.2\% and 51.4\%. A pooled rate near 0.5 does not imply chance-level responses at every speed. Likewise, high choice rates in both directions does not by itself identify a response bias or its perceptual cause.

\section{Interpretive Boundaries}
The direction reports and choice summaries use different tasks and different numbers of observations per condition. The direction ratings therefore cannot explain individual resistance judgments without an additional analysis and an appropriate repeated-measurement design. These supplemental analyses are descriptive and do not establish participant subgroups or a causal relationship between explicit motion perception and resistance judgments. No participant was excluded on the basis of these patterns, and no sensitivity split was used to replace the full-sample results.

In Experiment 1, the mean C-D gain at the PSE was below 1.0 at each tested repetition rate. The gain denotes displayed displacement divided by baseline input displacement. The 4SAM stimulus used changes in luminance to evoke apparent motion while the cursor followed the baseline input--position mapping.